\pdfoutput=1
\PassOptionsToPackage{table,dvipsnames}{xcolor}
\RequirePackage{fix-cm}
\documentclass[11pt]{article}
\usepackage[preprint]{acl}
\usepackage{times}
\usepackage{latexsym}
\usepackage[T1]{fontenc}
\usepackage[utf8]{inputenc}
\usepackage[scaled=0.95]{cabin}
\usepackage{microtype}
\usepackage{inconsolata}

\renewcommand{\texttt}[1]{{\normalfont\ttfamily #1}}
\usepackage{amsmath,amssymb}
\usepackage{booktabs,array,tabularx,multirow}
\usepackage{graphicx}
\usepackage{float}
\usepackage{enumitem}
\usepackage{placeins}
\usepackage{setspace}
\usepackage[most]{tcolorbox}
\usepackage{fontawesome5}
\usepackage{refcount}
\definecolor{RBBand}{HTML}{F2F5F8}
\definecolor{RBBar}{HTML}{B8CBE0}
\definecolor{gcbtitle}{HTML}{0B1D3A}
\definecolor{gcbfg}{HTML}{1B2838}
\definecolor{gcbbg}{HTML}{F3F7FD}
\definecolor{gcbborder}{HTML}{D4E2F7}
\definecolor{gcbaccent}{HTML}{1A56DB}
\definecolor{gcblink}{HTML}{1D4ED8}
\definecolor{gcbmetalabel}{HTML}{0F294D}
\definecolor{gcbmuted}{HTML}{5A6A82}
\newcommand{\pbar}[1]{\textcolor{RBBar}{\rule{#1pt}{4.6pt}}}

\begin{document}

% ============================================================================
% Page 1: Full-width modern arXiv technical-report front page
% ============================================================================
\onecolumn
\thispagestyle{plain}
\vspace*{-0.55cm}
{%
  \setlength{\parindent}{0pt}%
  \setlength{\parskip}{0pt}%
  \centering
  {\sffamily\bfseries\fontsize{20.5}{25}\selectfont\color{gcbtitle}%
    \raisebox{-0.18em}{\includegraphics[height=1.10em,trim=55 75 55 75,clip]{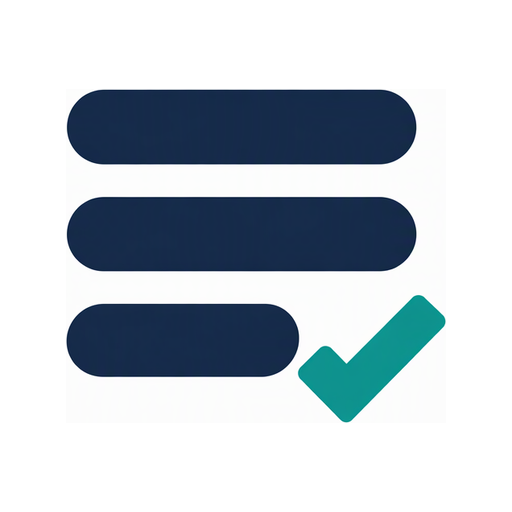}}\hspace{0.28em}%
    GoodCodeBench: Evaluating Repository-Level\\Maintainability Agents from Real Code Reviews\par}%
  \vskip 0.34cm
  {\sffamily\bfseries\fontsize{11.2}{15}\selectfont\color{black}%
    Peiyang Liu$^{1,2,*}$,\hspace{0.45em}Liang Wang$^{3}$,\hspace{0.45em}Nan Yang$^{3}$,\hspace{0.45em}Furu Wei$^{3}$,\hspace{0.45em}Xi Wang$^{2}$,\hspace{0.45em}Wei Ye$^{1,\dagger}$\par}%
  \vskip 0.16cm
  {\fontsize{9.2}{12.2}\selectfont\color{gcbfg}%
    $^{1}$National Engineering Research Center for Software Engineering, Peking University\\
    $^{2}$School of Software and Microelectronics, Peking University\hspace{1.1em}$^{3}$Microsoft Research\par}%
  \vskip 0.08cm
  {\fontsize{8.5}{11}\selectfont\color{gcbmuted}%
    $^{*}$Work done during internship at Microsoft Research.\qquad $^{\dagger}$Corresponding author.\par}%
}
\vskip 0.28cm
\begin{tcolorbox}[
  enhanced,
  colback=gcbbg,
  colframe=gcbborder,
  boxrule=0.65pt,
  arc=8pt,
  left=0.55cm,
  right=0.55cm,
  top=0.30cm,
  bottom=0.30cm,
  before skip=0pt,
  after skip=0pt
]
  \setlength{\parindent}{0pt}%
  \setlength{\parskip}{0pt}%
  {\centering\sffamily\bfseries\large\color{gcbaccent}Abstract\par}%
  \vskip 0.16cm
  {\fontsize{9.7}{12.6}\selectfont\color{gcbfg}LLMs increasingly write production code, yet most benchmarks only check expected test outputs. Selected on test pass rates, models grow strong at passing tests while code maintainability goes unmeasured. In real pull requests, reviewers ask authors to decouple modules, clean up APIs, simplify logic, or remove duplicate code on branches where tests already pass. We present \textsc{GoodCodeBench}, a benchmark of 100 code-review tasks across 91 GitHub repositories, 13 languages, and 7 offline Docker lanes spanning modularity, API design, duplication, complexity, testability, and readability. In offline containers without later Git history, agents edit code to address the review. Patches that compile and pass existing tests are graded by three LLM judges from distinct model families (given downstream callers and the human merged fix to check completeness while allowing alternative designs) and static complexity and duplication checks. Across 27 models (2,700 runs), 92.1\% of patches compile and keep existing tests passing. Yet keeping tests green does not resolve the review: 46.8\% of test-passing patches fail maintainability review due to partial migrations, thin wrappers, or silent bugs on untested paths. Only 49.0\% of runs earn unanimous three-judge approval, led by GPT-6.2 Astra (79\%), GPT-6.2 Sol (75\%), and Claude Fable 5.2 (72\%), while open-weight Kimi-K3.1-Pro reaches 41\% (ahead of Qwen3.8-2.4T-A95B and Kimi-K3 at 38\%) and models keeping tests green on over 95\% of tasks score as low as 26\%.\par}%
  \vskip 0.24cm
  {\small\color{gcbmetalabel}\hypersetup{urlcolor=gcblink}%
    \setlength{\parskip}{2.6pt}%
    {\sffamily\bfseries\faEnvelope\hspace{0.35em}Correspondence:}\hspace{0.35em}\href{mailto:liupeiyang@pku.edu.cn}{\texttt{liupeiyang@pku.edu.cn}} \;\textbar\; \href{mailto:wangxi5629@pku.edu.cn}{\texttt{wangxi5629@pku.edu.cn}}\par
    {\sffamily\bfseries\faGlobe\hspace{0.35em}Project Page:}\hspace{0.35em}\url{https://peiyangliu.github.io/GoodCodeBench/}\par
    {\sffamily\bfseries\faGithub\hspace{0.35em}Code \& Docker:}\hspace{0.35em}\href{https://github.com/PeiYangLiu/GoodCodeBench}{\texttt{github.com/PeiYangLiu/GoodCodeBench}} \;\textbar\; \href{https://hub.docker.com/r/ttv56/goodcodebench}{\texttt{hub.docker.com/r/ttv56/goodcodebench}}\par
    {\sffamily\bfseries\faDatabase\hspace{0.35em}Datasets:}\hspace{0.35em}\href{https://huggingface.co/datasets/PeiyangLiu/GoodCodeBench}{\texttt{huggingface.co/datasets/PeiyangLiu/GoodCodeBench}} \;\textbar\; \href{https://huggingface.co/datasets/PeiyangLiu/GoodCodeBench-Runs}{\texttt{GoodCodeBench-Runs}}\par
  }%
\end{tcolorbox}

\vspace{0.42cm}
\begingroup
\setlength{\intextsep}{0pt}
\begin{figure}[H]
  \centering
  \includegraphics[width=0.98\textwidth]{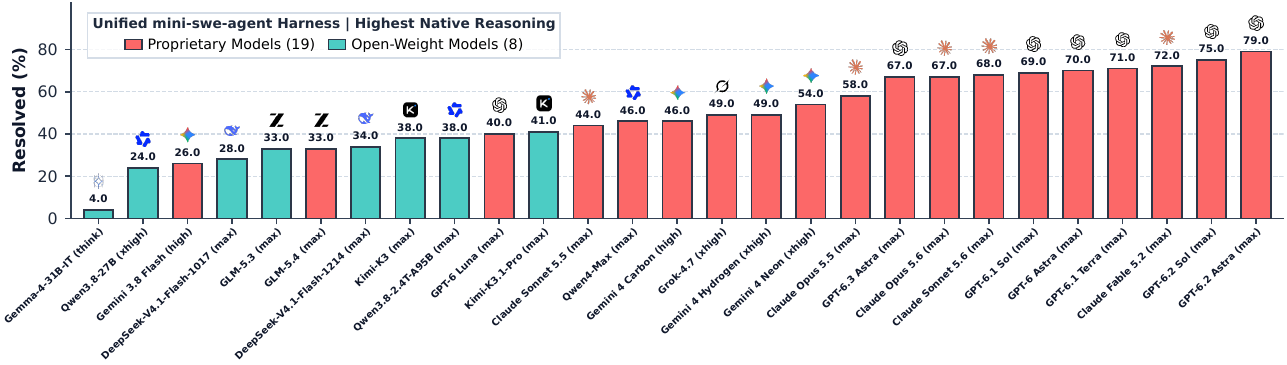}
  \caption{Resolution rates across 27 models (19 proprietary in coral, 8 open-weight in teal) run in the same \texttt{mini-swe-agent} harness at each model's highest supported reasoning effort on \textsc{GoodCodeBench} ($N=100$ tasks, 2,700 runs), ordered by Resolved score (Table~\ref{tab:leaderboard_main}). While 92.1\% of runs pass Gate~1, unanimous maintainability approval spans 4.0\% (Gemma-4-31B-IT) to 79.0\% (GPT-6.2 Astra), averaging 49.0\%.}
  \label{fig:leaderboard}
\end{figure}
\endgroup

% ============================================================================
% Page 2+: Standard two-column ACL preprint layout
% ============================================================================
\clearpage
\twocolumn

\section{Introduction}\label{sec:intro}

LLMs and coding agents now write and revise production software. Because benchmarks guide post-training, agent design, and model selection~\citep{dehghani2021lottery}, systems excel at what suites reward: turning failing tests green, from function generation~\citep{chen2021codex} to \emph{Fail-to-Pass} bug repair~\citep{jimenez2024swebench,mundler2024swtbench,pan2025swegym}. Yet few benchmarks test whether AI-written code stays modular and maintainable, though review studies show most maintainer critiques target module boundaries, API contracts, and maintainability on branches whose tests already pass~\citep{bacchelli2013expectations,beller2014modern,bosu2015useful,sadowski2018modern}.

\begin{figure*}[t]
    \centering
    \includegraphics[width=\textwidth,trim=6bp 10bp 6bp 6bp,clip]{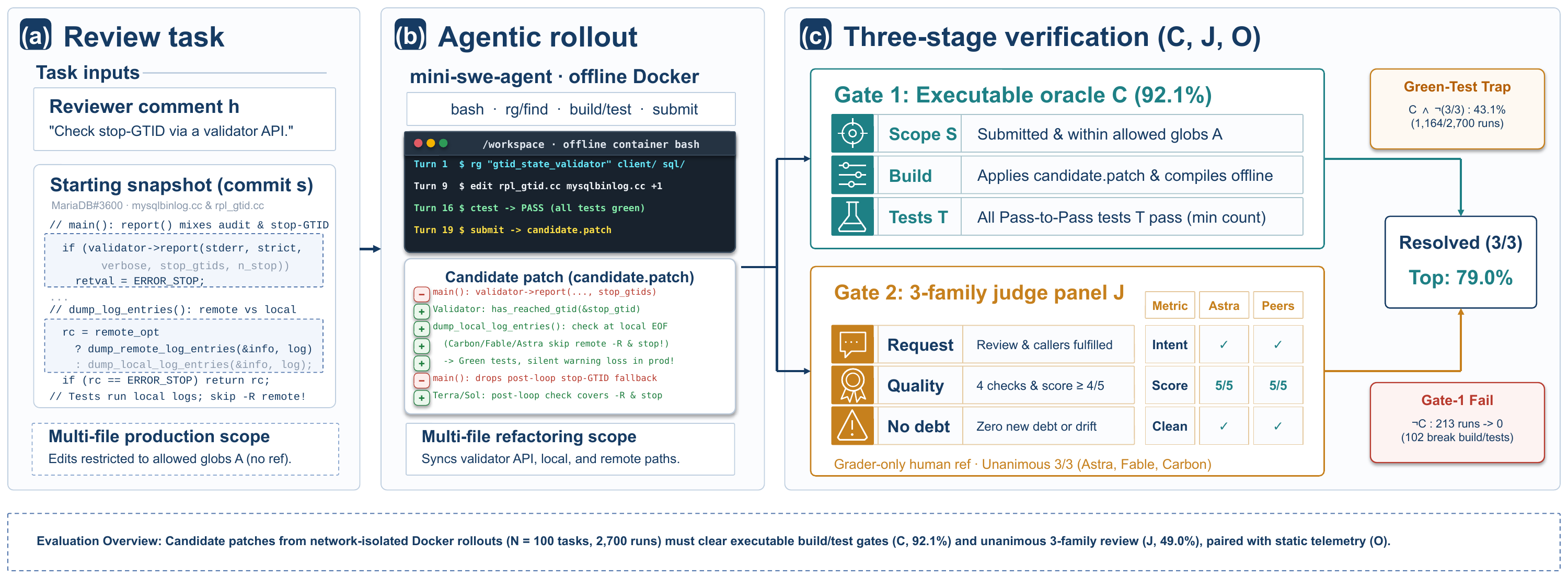}
    \caption{\textsc{GoodCodeBench} workflow and evaluation pipeline (2,700 runs). (a) Pre-review snapshot and critique on \texttt{MariaDB\#3600}, asking to decouple \texttt{stop-position} GTID checks from \texttt{report()} via a validator API. (b) Offline rollout via \texttt{mini-swe-agent}: Gemini 4 Carbon, Claude Fable 5.2, and GPT-6 Astra all pass tests yet check stop-GTIDs only at local-file EOF, silently dropping remote-stream warnings that GPT-6.1 Terra and GPT-6.1 Sol preserve. (c) Three-stage verification combining Gate~1 build/test checks ($C$), a three-family LLM judge panel ($\mathcal{J}$) with a grader-only reference commit, and static analysis ($\mathcal{O}$).}
    \label{fig:protocol}
\end{figure*}

Pull request \texttt{MariaDB\#3600} in MariaDB's C++ \texttt{mysqlbinlog} utility illustrates this \emph{Pass-to-Pass} blind spot. On a passing branch, \texttt{Binlog\_gtid\_state\_validator::report()} mixed audit reporting with checking whether a requested \texttt{stop-position} GTID was reached, so a maintainer asked to separate that stop check into a validator query method called from \texttt{mysqlbinlog.cc}. Inside our offline container, all three flagship judge models (Gemini 4 Carbon, Claude Fable 5.2, and GPT-6 Astra) added \texttt{has\_reached\_gtid()}, simplified \texttt{report()} in \texttt{main()}, and kept MariaDB's test suite green. Yet all three placed the check exclusively at end-of-file inside \texttt{dump\_local\_log\_entries()} (Figure~\ref{fig:protocol}b): because existing tests only ran local logs, the build stayed green while remote binlog streams (\texttt{dump\_remote\_log\_entries()}) and early-stop exits silently lost unreached-GTID warnings (whereas GPT-6.1 Terra and GPT-6.1 Sol guarded all paths via post-loop fallback checks and passed review).

Unit tests check covered input-output cases~\citep{barr2015oracle,qi2015patchcorrectness} while saying little about internal structure~\citep{parnas1972modules,fowler1999refactoring}. When coding agents~\citep{yang2024sweagent,wang2025openhands,chen2024selfdebug} edit passing branches, incomplete coverage creates a \textbf{Green-Test Trap}: an agent compiles and keeps existing tests green while leaving a migration half-finished, hiding coupling in a thin wrapper, deleting untested checks, or breaking callers. Because flawed patches pass test-only checks, they score identically while adding regression risk and technical debt maintainers reject~\citep{chidamber1994metrics,kim2014field,mcintosh2016quality,coelho2025qualitative}.

Evaluating Pass-to-Pass maintainability resolution poses three challenges:
\begin{enumerate}[leftmargin=1.4em,itemsep=1pt,topsep=2pt]
    \item \textbf{No single right design.} Maintainers state structural goals briefly (median 322.5 characters), leaving helper boundaries open. Text overlap metrics~\citep{ren2020codebleu,li2022codereviewer} penalize valid alternatives, while existing tests miss structural shortcuts.
    \item \textbf{Verifying cross-file completeness.} Refactoring often touches callers, caches, or edge cases omitted from the comment. Showing agents the merged follow-up commit leaks the answer, whereas graders need it to verify completeness while accepting valid alternatives.
    \item \textbf{Single LLM judges skew reviews.} Single judges favor their own family~\citep{panickssery2024selfpref}, reward longer diffs~\citep{dubois2024lengthcontrolled}, and vary in strictness~\citep{zheng2023judging,wang2024fairjudge}, motivating a multi-reviewer panel~\citep{bavota2015foureyes} across model families.
\end{enumerate}

We introduce \textsc{GoodCodeBench}, an executable benchmark of 100 maintainability tasks from 100 pull requests across 91 GitHub repositories and 13 languages. Each task runs offline in a pinned Docker container at the pre-review commit, where tests pass and later Git history is stripped to hide the follow-up fix. Patches that compile, stay in scope, and keep tests green (Gate~1) undergo static analysis~\citep{mccabe1976complexity,oman1992metrics,roy2007survey} and review by three judge families (GPT-6 Astra, Claude Fable 5.2, and Gemini 4 Carbon) given callers and the human follow-up fix. Evaluating 27 models (19 proprietary, 8 open-weight; 2,700 runs), we contribute:
\begin{itemize}[leftmargin=1.3em,itemsep=1pt,topsep=2pt]
    \item \textbf{Multi-Language Maintainability Benchmark}: 100 executable PR review tasks across 91 repositories, 13 languages, and 7 offline Docker lanes spanning Modularity, API Design, Duplication, Complexity, Testability, and Readability (Section~\ref{sec:construction}).
    \item \textbf{Execution and Reference-Guided Grading}: A three-stage pipeline combining offline build-and-test guards, static analysis, and a three-family LLM panel given repository context and the human follow-up commit to catch missed callers while accepting valid alternative designs (Section~\ref{sec:protocol}).
    \item \textbf{Benchmarking 27 Agents and Failure Taxonomy}: Across 2,700 runs (Figure~\ref{fig:leaderboard}), 92.1\% of patches pass Gate~1, yet 46.8\% of those fail unanimous maintainability review (49.0\% resolved overall, led by GPT-6.2 Astra at 79\%, GPT-6.2 Sol at 75\%, and Claude Fable 5.2 at 72\%, with open-weight Kimi-K3.1-Pro at 41\%), exposing four failure modes: half-finished migrations, thin wrappers, broken untested paths, and over-refactoring (Sections~\ref{sec:results} and~\ref{sec:trap}).
    \item \textbf{Bias Control}: Because LLM judges favor longer or own-family patches (Claude Fable 5.2 approves 100\% of its green patches), 3/3 cross-family unanimity blocks lone self-approvals, and excluding same-vendor judges keeps rankings stable (Fable 5.2 holds 72\%, Section~\ref{sec:judges}).
\end{itemize}

\section{From Pull Requests to Executable Tasks}\label{sec:construction}

\subsection{Anatomy of a Maintainability Task}\label{sec:task}

Each task starts from an open GitHub pull request right before human review, at a commit $s$ where the project already builds and passes its test suite $\mathcal{T}$. Given the pull-request context and diff, the agent receives the verbatim review comment $h$ and modifiable production files $\mathcal{A}$, and must restructure the code while keeping $\mathcal{T}$ green.

Unlike synthetic benchmarks with explicit refactoring recipes~\citep{gautam2025refactorbench}, real review comments are brief design nudges (median 322.5 characters). In \texttt{YARP\#2293} (C\#), a pull request in Microsoft's reverse proxy moved synchronous route checks into a validator class while leaving async checks in one large class. The reviewer wrote: \emph{``Also move timeout validation to a route validator. You didn't move any of the others because they're async, right? It might be worth making the abstraction async (ValueTask) so we can pull out the rest of the validation.''} Satisfying that comment requires making \texttt{IRouteValidator} async, moving four policy checks out of \texttt{ConfigValidator}, wiring them into dependency injection, and preserving error order. Similarly, in \texttt{Sentry Rust\#479} (Rust), an error-tracking SDK with platform \texttt{\#[cfg]} profiling flags scattered across client code, a one-sentence request to avoid repeated flags requires moving hooks, state globals, and debug-image helpers into a \texttt{profiling} submodule with no-op stubs for Windows and disabled builds.

\subsection{Curation, Isolation, and Test Protection}\label{sec:engine}

Our pipeline prevents data leakage and test-tampering shortcuts via three safeguards (Appendix~\ref{app:construction}):
\begin{itemize}[leftmargin=1.3em,itemsep=1pt,topsep=2pt]
    \item \textbf{Design-Review Filtering.} From 2022 to 2026 GitHub pull requests across compilers, databases, runtimes, and frameworks, we discard bug fixes, new features, and style nits~\citep{bosu2015useful,vijayvergiya2024autocommenter} to isolate behavior-preserving structural reviews~\citep{fowler1999refactoring,alomar2022refactoringreview} across 100 pull requests in 91 repositories.
    \item \textbf{Offline Containers.} Each task runs in a pinned Docker image with compilers and package caches pre-loaded for offline execution (\texttt{network=none}). Repositories are reset to commit $s$ with later commits, tags, reflogs, and remotes stripped so the follow-up commit cannot be recovered.
    \item \textbf{Test-Suite Guards.} Scope $\mathcal{A}$ restricts edits to production files while standalone tests are reset before grading. On 23 tasks where signature changes affect unit-test callers, named test files may be edited only to update call sites without deleting tests or weakening assertions, and log parsers enforce minimum test counts so zero-test runs fail.
\end{itemize}

\begin{table}[t]
\centering
\small
\setlength{\tabcolsep}{3.5pt}
\renewcommand{\arraystretch}{1.05}
\resizebox{\columnwidth}{!}{%
\begin{tabular}{@{}lrrl@{}}
\toprule
\textbf{Stratum} & \textbf{Tasks} & \textbf{Share} & \textbf{Dist.} \\
\midrule
\rowcolor{RBBand}\multicolumn{4}{l}{\textit{Maintainability Categories (6 classes)}} \\
Modularity & 33 & 33.0\% & \pbar{29.7} \\
API Design & 25 & 25.0\% & \pbar{22.5} \\
Duplication & 20 & 20.0\% & \pbar{18.0} \\
Complexity & 18 & 18.0\% & \pbar{16.2} \\
Testability & 3 & 3.0\% & \pbar{2.7} \\
Readability & 1 & 1.0\% & \pbar{0.9} \\
\midrule
\rowcolor{RBBand}\multicolumn{4}{l}{\textit{Offline Execution Lanes (7 lanes, 13 languages)}} \\
\texttt{native} {\scriptsize (C++ 17, C/C++ 8)} & 25 & 25.0\% & \pbar{22.5} \\
\texttt{rust} {\scriptsize (Rust)} & 20 & 20.0\% & \pbar{18.0} \\
\texttt{jvm} {\scriptsize (Java 9, Scala 8, Kotlin 2)} & 19 & 19.0\% & \pbar{17.1} \\
\texttt{csharp} {\scriptsize (C\#)} & 11 & 11.0\% & \pbar{9.9} \\
\texttt{gopy} {\scriptsize (Go)} & 11 & 11.0\% & \pbar{9.9} \\
\texttt{tsjs} {\scriptsize (TypeScript 5, JavaScript 2)} & 7 & 7.0\% & \pbar{6.3} \\
\texttt{scripted} {\scriptsize (PHP 5, Ruby 1, Swift 1)} & 7 & 7.0\% & \pbar{6.3} \\
\midrule
\textbf{Total} {\scriptsize (91 repos, 100 PRs)} & \textbf{100} & \textbf{100.0\%} & \\
\bottomrule
\end{tabular}%
}
\caption{\textsc{GoodCodeBench} composition across 6 maintainability categories and 7 offline Docker lanes ($N=100$), spanning 91 repositories; 27 tasks come from 2025 to 2026 pull requests.}
\label{tab:coverage}
\end{table}

\subsection{Language and Category Coverage}\label{sec:coverage}

Table~\ref{tab:coverage} summarizes language and category coverage (Appendix Figure~\ref{fig:composition}). Statically typed languages make up 86\% of tasks, led by C/C++ (25\%) and Rust (20\%) alongside JVM, C\#, and Go, with 14\% in TypeScript, JavaScript, PHP, Ruby, and Swift. Refactoring these codebases requires coordinating C++ headers, Rust lifetimes, generic bounds, and dependency injection across files. Modularity (33\%) and API Design (25\%) lead the six categories ahead of Duplication, Complexity, Testability, and Readability, spanning 2022 to 2026 pull requests across 91 repositories.

\section{Evaluation Pipeline and Reference-Guided Grading}\label{sec:protocol}

\subsection{Standardized Offline Execution}\label{sec:interface}

Every agent runs offline (\texttt{network=none}) in an isolated Docker container via \texttt{mini-swe-agent}~\citep{yang2024sweagent}. All agent and judge calls execute at each model's highest natively supported reasoning setting (Appendix~\ref{app:agent_prompt}) with full context and output budgets. Given review comment $h$ and pre-review codebase $s$ (Appendix~\ref{app:agent_prompt}) with the follow-up commit stripped from git history, the agent explores \texttt{/workspace}, edits code, and runs local builds and existing tests for up to 200 steps before verification on a clean checkout of $s$.

\subsection{Three-Stage Maintainability Evaluation}\label{sec:gates}

\paragraph{Gate 1: Build, Scope, and Existing Tests ($C$).}
Since pre-review code $s$ already passes tests, Gate~1 checks functional preservation and scope hygiene. A patch clears Gate~1 ($C=1$) if the agent exits cleanly with a non-empty diff, edits in-scope production files without modifying tests, compiles offline, and passes existing tests above the task's minimum test count (blocking skipped suites). Failing runs receive $C=0$.

\paragraph{Gate 2: Multi-Family Judge Panel ($\mathcal{J}$).}
Each green build ($C=1$) enters an anonymized grading packet evaluated independently by a three-family LLM judge panel: \textbf{GPT-6 Astra} (OpenAI), \textbf{Claude Fable 5.2} (Anthropic), and \textbf{Gemini 4 Carbon} (Google). Each packet (Appendix~\ref{app:judge_prompt}) contains verbatim review $h$, full pre-review source files, the candidate diff, build and test execution counts, AST-extracted definitions of unmodified downstream callers referencing changed symbols, and the human author's follow-up commit. Hidden from coding agents, the human commit serves strictly as a completeness reference: our rubric accepts alternative designs, helper boundaries, and naming whenever they fulfill the review's structural intent.

Each judge checks four boolean criteria (\texttt{fulfills\_review}, \texttt{behavior\_preserved} across tested and untested paths, \texttt{substantive\_improvement}, and \texttt{no\_regression}) plus a five-point quality score. A judge approves a patch only when \texttt{decision="pass"}, all four checks hold, and \texttt{quality\_score} $\ge 4$; a task is \textbf{Resolved} only when a patch clears Gate~1 ($C=1$) and earns approval from all three judges (any green build that fails review is a Green-Test Trap). Reference-guided grading catches omissions while respecting valid alternatives: on \texttt{llama.cpp\#32669} (C++), centralizing floating-point precision across graph builders, the reference commit reveals all six target model architectures, so GPT-6.1 Terra's patch fails review for missing \texttt{build\_moe\_ffn}. Conversely, valid lookup-map consolidations in \texttt{typedb\#6632} (Java; GPT-6.1 Sol, Kimi-K3) and macro trait deduplications in \texttt{iroha\#2582} (Rust; Claude Fable 5.2, Kimi-K3) pass review despite differing in structure from the human commit.

\paragraph{Axis 3: Static Code Metrics ($\mathcal{O}$).}
Across the 2,407 green builds spanning the 97 tasks whose pre-review target file contains measurable functions (80 runs on 3 declaration-only files lack a baseline function count), we run Lizard and Pygments~\citep{mccabe1976complexity,oman1992metrics,roy2007survey} to measure paired shifts in peak and mean cyclomatic complexity ($\Delta\mathrm{CC}_{\max}$, $\Delta\mathrm{CC}_{\mathrm{mean}}$), maximum function length ($\Delta\mathrm{NLOC}_{\max}$), and Type-1 code-clone ratio.

\section{Benchmark Results Across Twenty-Seven Models}\label{sec:results}

\begin{table}[t]
\centering
\small
\setlength{\tabcolsep}{3.2pt}
\renewcommand{\arraystretch}{0.91}
\resizebox{\columnwidth}{!}{%
\begin{tabular}{@{}rlrrrrr@{}}
\toprule
\textbf{\#} & \textbf{Model} & \textbf{Gate 1} & \textbf{Resolved} & \textbf{95\% CI} & \textbf{Res. / Gate 1} & \textbf{LOFO} \\
\midrule
1 & GPT-6.2 Astra & 96 & \textbf{79} & [71, 87] & \textbf{82.3\%} & \textbf{93} \\
2 & GPT-6.2 Sol & 95 & 75 & [66, 83] & 78.9\% & 88 \\
3 & Claude Fable 5.2 & 98 & 72 & [63, 81] & 73.5\% & 72 \\
4 & GPT-6.1 Terra & 98 & 71 & [62, 80] & 72.4\% & 82 \\
5 & GPT-6 Astra & 97 & 70 & [61, 79] & 72.2\% & 84 \\
6 & GPT-6.1 Sol & 97 & 69 & [60, 78] & 71.1\% & 84 \\
7 & Claude Sonnet 5.6 & \textbf{99} & 68 & [59, 77] & 68.7\% & 69 \\
8 & Claude Opus 5.6 & 96 & 67 & [58, 76] & 69.8\% & 68 \\
9 & GPT-6.3 Astra & 94 & 67 & [58, 76] & 71.3\% & 87 \\
10 & Claude Opus 5.5 & 88 & 58 & [48, 67] & 65.9\% & 58 \\
11 & Gemini 4 Neon & 97 & 54 & [44, 64] & 55.7\% & 54 \\
12 & Gemini 4 Hydrogen & 97 & 49 & [40, 59] & 50.5\% & 49 \\
13 & Grok-4.7 & 94 & 49 & [39, 59] & 52.1\% & 49 \\
14 & Gemini 4 Carbon & 96 & 46 & [36, 56] & 47.9\% & 46 \\
15 & Qwen4-Max & \textbf{99} & 46 & [36, 56] & 46.5\% & 46 \\
16 & Claude Sonnet 5.5 & 83 & 44 & [34, 54] & 53.0\% & 44 \\
17 & Kimi-K3.1-Pro$^*$ & 97 & 41 & [31, 51] & 42.3\% & 41 \\
18 & GPT-6 Luna & 96 & 40 & [30, 50] & 41.7\% & 61 \\
19 & Qwen3.8-2.4T-A95B$^*$ & 92 & 38 & [29, 48] & 41.3\% & 38 \\
20 & Kimi-K3$^*$ & 93 & 38 & [29, 48] & 40.9\% & 38 \\
21 & DeepSeek-V4.1-Flash-1214$^*$ & 95 & 34 & [25, 43] & 35.8\% & 34 \\
22 & GLM-5.4 & 87 & 33 & [24, 42] & 37.9\% & 33 \\
23 & GLM-5.3$^*$ & 78 & 33 & [24, 42] & 42.3\% & 33 \\
24 & DeepSeek-V4.1-Flash-1017$^*$ & 96 & 28 & [20, 37] & 29.2\% & 28 \\
25 & Gemini 3.8 Flash & 97 & 26 & [18, 35] & 26.8\% & 27 \\
26 & Qwen3.8-27B$^*$ & 75 & 24 & [16, 33] & 32.0\% & 24 \\
27 & Gemma-4-31B-IT$^*$ & 57 & 4 & [1, 8] & 7.0\% & 4 \\
\midrule
 & \textbf{Total (2,700)} & \textbf{2,487} & \textbf{1,323} & & \textbf{53.2\%} & \\
\bottomrule
\end{tabular}%
}
\caption{\textsc{GoodCodeBench} leaderboard ($N=100$; $^*$ open-weight; counts equal percentages). Columns report Gate~1 runs that compile and keep existing tests passing, unanimous three-judge passes (Resolved) with bootstrap 95\% CIs~\citep{efron1979bootstrap}, share of test-passing patches passing review (Res. / Gate~1), and leave-one-family-out scores without same-vendor judges (LOFO).}
\label{tab:leaderboard_main}
\end{table}

\subsection{Keeping Existing Tests Green Does Not Mean Clean Code}\label{sec:mainresults}

Across all 2,700 runs (27 models evaluated on 100 tasks; Table~\ref{tab:leaderboard_main}, Figure~\ref{fig:leaderboard}, and Appendix Table~\ref{tab:main}), \textbf{2,487 patches (92.1\%)} clear Gate~1 without breaking builds or existing tests. Most modern models rarely break existing tests when editing code: twenty-one of the twenty-seven models keep builds and tests green on 92 to 99 of the 100 tasks, including Claude Sonnet 5.6 and Qwen4-Max (99), Claude Fable 5.2 and GPT-6.1 Terra (98), and Gemini 4 Neon, Gemini 4 Hydrogen, Gemini 3.8 Flash, and Kimi-K3.1-Pro (97).

Keeping existing tests passing, however, is much easier than actually satisfying the code review. Under the three-family LLM judge panel, nearly half of all test-passing patches (\textbf{1,164 of 2,487, or 46.8\%}) fall into the Green-Test Trap, leaving structural debt or incomplete refactoring behind despite green tests. As a result, only \textbf{49.0\%} of all 2,700 runs (1,323 patches) are resolved. Green-build conversion (Res. / Gate~1) varies over threefold among models with 92 to 99 green builds, from \textbf{82.3\%} on GPT-6.2 Astra and \textbf{78.9\%} on GPT-6.2 Sol down to \textbf{26.8\%} on Gemini 3.8 Flash and \textbf{29.2\%} on DeepSeek-V4.1-Flash-1017.

Resolution rates group the 27 models into clear capability tiers (Table~\ref{tab:leaderboard_main}, with bootstrap 95\% CIs~\citep{efron1979bootstrap} and LOFO scores). The nine-model frontier tier (67\% to 79\%) is led by \textbf{GPT-6.2 Astra} (\textbf{79\%}) and \textbf{GPT-6.2 Sol} (\textbf{75\%}), followed by \textbf{Claude Fable 5.2} (\textbf{72\%}), \textbf{GPT-6.1 Terra} (\textbf{71\%}), GPT-6 Astra (70\%), GPT-6.1 Sol (69\%), \textbf{Claude Sonnet 5.6} (\textbf{68\%}, surging $+24$ points over Sonnet 5.5), \textbf{Claude Opus 5.6} (\textbf{67\%}, $+9$ over Opus 5.5), and GPT-6.3 Astra (67\%). Even the top model still fails review on 17.7\% of its test-passing patches, often updating a target class while missing callers or leaving dead helpers. Mid-tier models span 33\% to 58\%, led by \textbf{Claude Opus 5.5} (58\%, losing 8 tasks to out-of-scope test edits), \textbf{Gemini 4 Neon} (54\%), \textbf{Gemini 4 Hydrogen} and \textbf{Grok-4.7} (49\%), \textbf{Gemini 4 Carbon} and \textbf{Qwen4-Max} (46\%), \textbf{Claude Sonnet 5.5} (44\%, 13 scope fails), open-weight leader \textbf{Kimi-K3.1-Pro} (\textbf{41\%}), \textbf{GPT-6 Luna} (40\%), \textbf{Qwen3.8-2.4T-A95B} and \textbf{Kimi-K3} (38\%), \textbf{DeepSeek-V4.1-Flash-1214} (34\%, up 6 points over 1017), and \textbf{GLM-5.4} / \textbf{GLM-5.3} (33\%), while smaller or fast models fall to 24\% to 28\%, or 4\% on Gemma-4-31B-IT. Holm-Bonferroni McNemar tests across 351 pairs~\citep{mcnemar1947note,holm1979simple} separate 155 pairs on Resolved ($p_{\mathrm{Holm}} < 0.05$; Appendix Figure~\ref{fig:mcnemar_full}), with all nine frontier models beating Kimi-K3.1-Pro ($p_{\mathrm{Holm}} \le 0.044$) and the top seven beating Qwen4-Max ($p_{\mathrm{Holm}} \le 0.023$).

\subsection{Task Categories, Agent Behavior, and Contamination Check}\label{sec:strata}

Category breakdowns show where agents falter (Appendix Figure~\ref{fig:strata}). Across all 27 models, resolution rates average \textbf{58.9\%} on localized \textbf{Duplication} ($n=20$) and \textbf{55.8\%} on \textbf{Complexity} ($n=18$), where simplifying a function or merging copied helpers stays within one or two files. Resolution rates fall to 46.2\% on \textbf{Modularity} ($n=33$) and \textbf{40.3\%} on \textbf{API Design} ($n=25$), where interface or constructor edits ripple across traits, dependency injection, and callers. On API Design, the top three proprietary models reach 65.3\% versus 32.0\% for the top three open-weight models, a 33.3-point gap reflecting the cost of cross-file coordination. By language, top-three proprietary resolution rates are highest in PHP/Ruby/Swift at 85.7\% and JVM/C++/Rust at 80.0\% to 80.7\%, easing to 66.6\% in TypeScript/JavaScript and 60.6\% in C\# and Go, where stricter static types and package boundaries widen ripple effects.

Execution traces show how top agents avoid partial fixes (Appendix Figure~\ref{fig:behaviour_full}). Twenty-six of the 27 models edit two or more files on 72\% to 84\% of test-passing runs, and top agents span concise planners (\textbf{GPT-6.1 Sol}, \textbf{GPT-6 Astra}, \textbf{GPT-6.2 Astra}, \textbf{GPT-6.2 Sol}, and \textbf{GPT-6.3 Astra} at \textbf{16.0} to \textbf{31.0} median steps on resolved tasks; Kimi-K3.1-Pro at 28.0), mid-horizon solvers (\textbf{Claude Opus 5.6} and \textbf{Sonnet 5.6} at 38.0 to 39.5 steps), and deep verifiers (\textbf{Claude Fable 5.2} at \textbf{121.5} median steps with zero unanimous rejections across 98 green builds). Weaker models like Gemini 3.8 Flash and GLM-5.3 instead spend 80 to 114 median steps in edit-and-retest loops without checking callers. To check against pretraining data contamination, we test whether scores drop on newer PRs: 26 of the 27 models show no significant correlation with PR date after multiple-testing correction ($\rho \in [-0.260, +0.101]$, all $p_{\mathrm{Holm}} > 0.23$), with GPT-6 Astra at 70.4\% on 2025 to 2026 PRs versus 69.9\% on 2022 to 2024 PRs and Kimi-K3.1-Pro at 40.7\% versus 41.1\%; only Claude Opus 5.6 exhibits a significant decline on unanimous 3/3 (75.3\% vs.\ 44.4\%, $\rho = -0.331$, $p_{\mathrm{Holm}} = 0.027$), which becomes non-significant under majority 2/3 ($\rho = -0.067$, $p = 0.506$; Appendix Figure~\ref{fig:contamination}).

\paragraph{Non-Monotonicity Across Flagship Releases.}
Newer flagship releases do not monotonically improve Pass-to-Pass maintainability (Appendix~\ref{app:generational}). Although \textbf{GPT-6.3 Astra} (67\%) sits in the frontier tier, it trails \textbf{GPT-6.2 Astra} (79\%) by 12 points (17 vs.\ 5 discordant wins; unadjusted McNemar $p=0.017$, $p_{\mathrm{Holm}}=1.0$). Crucially, the regression replicates across every independent signal: Gate~1 (94 vs.\ 96), non-OpenAI LOFO (87 vs.\ 93), all three judges, and all four static metrics ($\Delta\mathrm{CC}_{\max}$: $-1.48$ vs.\ $-1.84$). The drop reflects untested-path regressions rather than misunderstood intent (\texttt{substantive\_improvement} stays 96.8\%): \texttt{no\_regression} failures rise $+9.9$ points on green builds (25.5\% vs.\ 15.6\%; paired $p=0.049$ on common green builds), concentrated in C/C++, Rust, and Go ($-20$ to $-27$ points), as rollouts shift to more fragmented steps (33.0 vs.\ 25.5 median turns, Wilcoxon $p=1.4\times 10^{-7}$) with 16\% fewer reasoning tokens per turn (632 vs.\ 752, $p=0.0011$). A complementary dynamic appears on Anthropic's line: \textbf{Claude Opus 5.5} (58\%) and \textbf{Sonnet 5.5} (44\%) trail \textbf{Claude Fable 5.2} (72\%) chiefly on scope discipline (8 and 13 prohibited test-file edits), whereas the subsequent 5.6 releases restore scope restraint---\textbf{Claude Sonnet 5.6} cuts scope failures from 13 to 0 and jumps $+24$ points to 68\% (30 vs.\ 6 discordant wins, exact McNemar $p=7.0\times 10^{-5}$, $p_{\mathrm{Holm}}=0.015$), and \textbf{Claude Opus 5.6} halves scope failures to 4, climbing to 67\% (71.3\% vs.\ Fable 5.2's 72.3\% on common green builds). Similarly, \textbf{Gemini 4 Hydrogen} (49\%) trails \textbf{Gemini 4 Neon} (54\%, $p=0.405$) despite matching its 97 green builds. Across families, Pass-to-Pass maintainability depends critically on scope discipline and untested-path restraint rather than Fail-to-Pass strength alone.

\section{Inside the Green-Test Trap}\label{sec:trap}

\begin{figure*}[t]
    \centering
    \includegraphics[width=\textwidth]{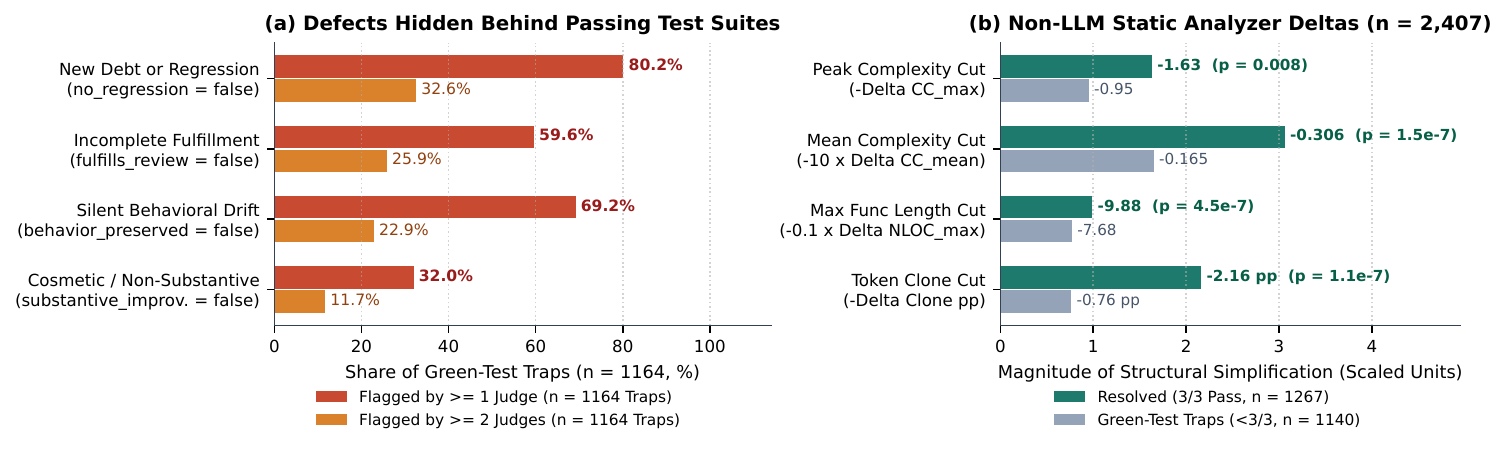}
    \caption{(a) Share of all 1,164 Green-Test Traps (unapproved test-passing patches) flagged by at least one and at least two judges per rubric criterion. (b) Lizard and Pygments structural deltas on 2,407 green builds with measurable target-file functions, comparing resolved patches ($n=1{,}267$) to Green-Test Traps ($n=1{,}140$).}
    \label{fig:failure_anatomy}
\end{figure*}

Gate~1 filters out 213 broken runs: 28 aborts, 83 empty or out-of-scope diffs, and 102 patches failing compilation or tests. The central puzzle lies in the 2,487 green builds (92.1\% of runs): 1,323 (53.2\%) resolve, while 1,164 (46.8\%) fail review.

\begin{table}[t]
\centering
\small
\setlength{\tabcolsep}{3.0pt}
\renewcommand{\arraystretch}{1.05}
\resizebox{\columnwidth}{!}{%
\begin{tabular}{@{}llll@{}}
\toprule
\textbf{Failure Archetype} & \textbf{Anchor Task} & \textbf{Why Gate 1 Passes} & \textbf{Hidden Defect} \\
\midrule
Half-Finished Migration & \texttt{cargo-contract\#1213} & Cargo suite passes & Library methods still print \\
Cosmetic Wrapper Shell & \texttt{scala-js\#4652} & 178 sbt tests pass & Old \texttt{createFrom} kept inside \\
Uncovered Path Omission & \texttt{ferveo\#139} (Rust/Py) & Cached-attr tests pass & Missing \texttt{\_\_eq\_\_} and \texttt{\_\_hash\_\_} \\
Collateral Over-Refactor & \texttt{libp2p\#4811} (Rust) & Single-item tests pass & Unbatches \texttt{IHAVE} control \\
\bottomrule
\end{tabular}%
}
\caption{Four recurring failure archetypes inside Gate~1 green builds ($C=1$), where test suites miss incomplete or unsafe design edits.}
\label{tab:archetypes}
\end{table}

\subsection{Four Archetypes of Green Failure}\label{sec:archetypes}

Comparing models on identical pull requests (Table~\ref{tab:archetypes}; Appendix~\ref{app:case_studies}) reveals four shortcuts behind green tests:

\paragraph{1. Half-Finished Migrations.}
In multi-caller API refactors, frontier models often stop once tests pass. On Rust's \texttt{cargo-contract\#1213} (\emph{``offload all printing to the caller''}), GPT-6.1 Sol strips gas-estimation prints and passes Cargo tests, yet leaves \texttt{InstantiateExec::display\_result} and \texttt{InstantiateDryRunResult::print} printing inside the library (unanimously rejected; Claude Fable 5.2 moves all formatting to the CLI and passes). On Scala's \texttt{metals\#5982}, GPT-6 Astra and GPT-6.1 Sol pass 116 tests with hover rename-map callers half-migrated, whereas GPT-6.1 Terra finishes the migration.

\paragraph{2. Cosmetic Shells Around Old Coupling.}
Models often add a requested type while hiding old coupling inside. On \texttt{scala-js\#4652}, binding a template array once without per-call template/length arguments, Kimi-K3 wraps \texttt{createFrom(template, length)} inside \texttt{TemplateArrayOps}, while DeepSeek-V4.1-Flash-1017 and GPT-6 Luna leave unbounded boxed lookups, failing review despite 178 green sbt tests. GPT-6.1 Terra, Claude Fable 5.2, GPT-6 Astra, and Gemini 4 Carbon simplify copying via \texttt{ArrayCreateOps[T]} and pass.

\paragraph{3. Uncovered Cache and Edge-Path Omissions.}
Tests rarely cover all cache or exit paths. Beyond \texttt{MariaDB\#3600} (Figure~\ref{fig:protocol}b), where Gemini 4 Carbon, Claude Fable 5.2, and GPT-6 Astra drop remote-stream and early-stop GTID warnings, models miss untested invariants on \texttt{ferveo\#139} (replacing PyO3 string variants with \texttt{FerveoVariant}). GPT-6 Astra wraps the Rust enum in \texttt{\#[pyclass]} and passes \texttt{pytest}, yet omits \texttt{\_\_richcmp\_\_} and \texttt{\_\_hash\_\_}; tests compare a cached singleton to itself, so fresh \texttt{FerveoVariant.simple} instances break equality and dict lookups (unanimously rejected; GPT-6.1 Terra and GPT-6.1 Sol implement both and pass).

\paragraph{4. Collateral Over-Refactoring.}
Models also over-generalize cleanups across untested boundaries. On \texttt{rust-libp2p\#4811} (unbatching outbound topic subscriptions), GPT-6.1 Terra, GPT-6 Luna, and DeepSeek-V4.1-Flash-1017 unbatch \texttt{RpcOut::\allowbreak Subscriptions} and pass. Claude Fable 5.2, GPT-6 Astra, and GPT-6.1 Sol also unbatch \texttt{RpcOut::Control}; single-item tests pass, yet all three fail review for splitting multi-topic \texttt{IHAVE} frames. On TypeScript's \texttt{ci-dokumentor\#186}, Gemini 4 Carbon passes tests yet throws on the first invalid file, losing per-file error aggregation that Claude Fable 5.2, GPT-6 Astra, and GPT-6.1 Sol preserve.

\subsection{Defect Rates and Static Telemetry}\label{sec:telemetry}

Across the 1,164 unapproved green builds, at least one judge flags new debt or regressions in 80.2\%, silent behavioral drift in 69.2\%, unfinished scope in 59.6\%, and non-substantive edits in 32.0\% (multi-judge rates in Figure~\ref{fig:failure_anatomy}a). Unit tests check covered outputs without verifying internal design or edge paths.

On the 2,407 green builds with measurable target-file functions (97 tasks), resolved patches ($n=1{,}267$) outperform Green-Test Traps ($n=1{,}140$) across all four indicators (one-sided Mann-Whitney $p \le 0.0077$, all two-sided $p \le 0.0155$; Figure~\ref{fig:failure_anatomy}b, Appendix Tables~\ref{tab:obj_quadrants} and \ref{tab:obj_metrics}): peak complexity ($\Delta\mathrm{CC}_{\max} = -1.63$ vs.\ $-0.95$), mean complexity ($-0.31$ vs.\ $-0.17$), function length ($-9.88$ vs.\ $-7.68$, $p = 4.5\times 10^{-7}$), and clones ($-2.16$ vs.\ $-0.76$ pp, $p = 1.1\times 10^{-7}$). Still, shrinkage is gameable: Qwen3.8-2.4T-A95B ($-11.60$) and GLM-5.3 ($-9.77$) post steep raw cuts yet resolve only 38\% and 33\%.

\section{Consensus and Bias Across Three Judge Families}\label{sec:judges}

\begin{figure*}[t]
    \centering
    \includegraphics[width=\textwidth]{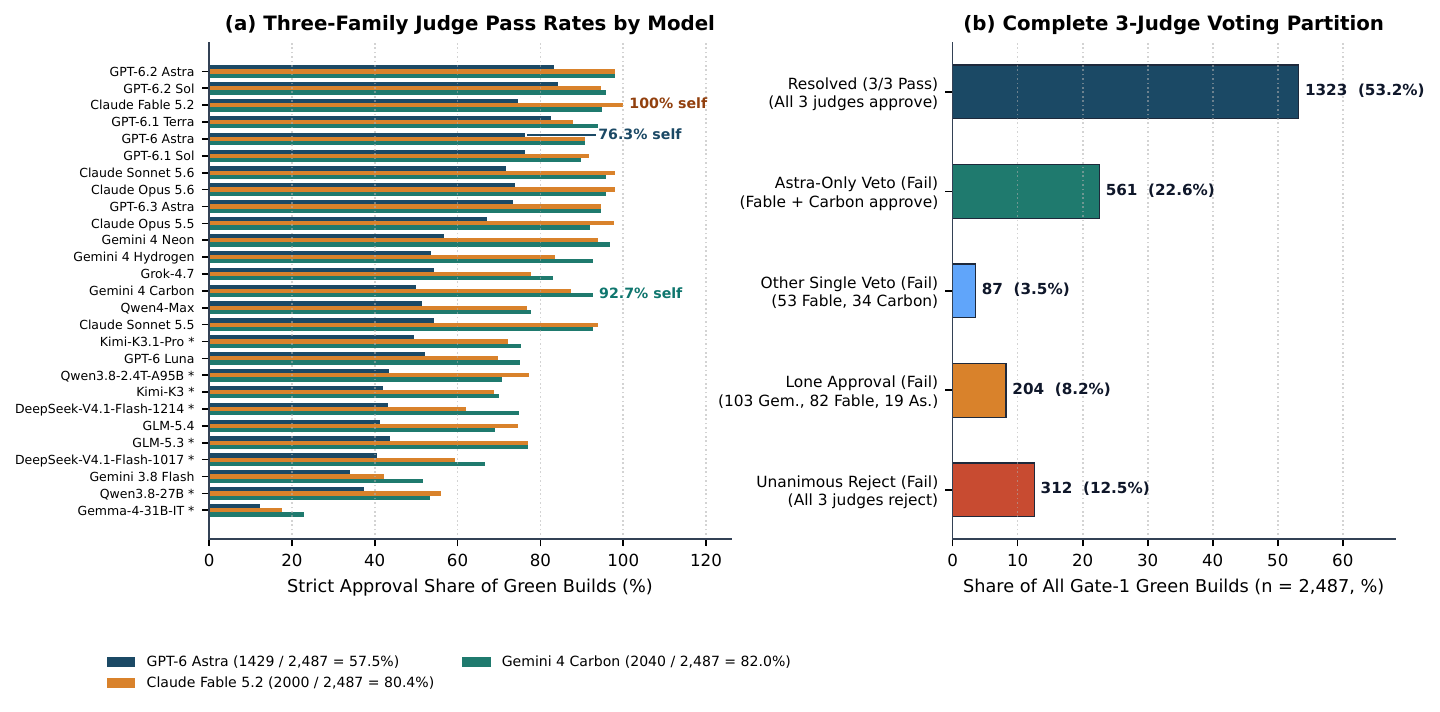}
    \caption{Inter-judge agreement across 2,487 test-passing patches. (a) Judge pass rates: GPT-6 Astra (57.5\%, 76.3\% self-pass), Claude Fable 5.2 (80.4\%, 100.0\% self-pass), Gemini 4 Carbon (82.0\%, 92.7\% self-pass). (b) All three judges reach the exact same verdict on 65.7\% of patches (1,635 of 2,487: 1,323 where all three vote pass and 312 where all three vote fail), while disagreeing on the remaining 34.3\% (852 patches, 561 Astra single-judge vetoes).}
    \label{fig:judges}
\end{figure*}

Grounding reviews in the human fix gives our three judge families a shared standard for merge readiness. Across 2,487 test-passing patches, inter-judge agreement is \textbf{65.7\%}: all three judges agree on \textbf{1,635 patches} and split on the remaining \textbf{852} (\textbf{34.3\%}), with pairwise agreement of 71.2\% to 89.1\% ($\kappa = 0.362$ to $0.642$). Splits reflect distinct approval bars (Figure~\ref{fig:judges}a): \textbf{GPT-6 Astra} passes \textbf{57.5\%} of green builds, whereas \textbf{Claude Fable 5.2} passes \textbf{80.4\%} and \textbf{Gemini 4 Carbon} passes \textbf{82.0\%}. Two patterns dominate these splits (Table~\ref{tab:regimes}, Appendix Table~\ref{tab:joint}): \textbf{561} Astra single-judge vetoes and \textbf{204} lone approvals from a lenient judge.

\subsection{Length and Self-Preference Biases}\label{sec:psychometrics}

A three-family panel curbs two rater biases: favoring longer diffs~\citep{zheng2023judging,dubois2024lengthcontrolled} and self-edits~\citep{panickssery2024selfpref}. Across green builds, lenient judges reward longer diffs (Spearman $\rho = +0.134$ for Fable 5.2 and $+0.132$ for Carbon, $p < 10^{-10}$) and self-edits: Fable 5.2 passes \textbf{100.0\%} of its own patches and Carbon passes \textbf{92.7\%}, producing 10 lone self-approvals. GPT-6 Astra is length-neutral ($\rho = -0.039, p = 0.055$) and passes \textbf{76.3\%} of its own patches with zero lone self-approvals. Unanimous 3/3 review blocks all 10 lone self-approvals and trims sprawling diffs: Fable 5.2 and Carbon both approve 81 of Carbon's 96 green builds (including 35 vetoed solely by Astra), yet Astra holds Carbon to 46\% resolved while passing 82.7\% of Terra's edits. Leave-one-family-out checks confirm that strictness, not family favoritism, drives this gap: dropping a model's own family leaves Fable 5.2 and Carbon unchanged from their 3/3 rates, while dropping Astra lifts OpenAI models by 11 to 21 points.

\begin{table}[t]
\centering
\small
\setlength{\tabcolsep}{2.8pt}
\renewcommand{\arraystretch}{1.04}
\resizebox{\columnwidth}{!}{%
\begin{tabular}{@{}llrr@{}}
\toprule
\textbf{Panel Outcome} & \textbf{Vote} $(\text{As, Fb, Gm})$ & \textbf{$C=1$} & \textbf{Share} \\
\midrule
Resolved (3/3 Pass) & \texttt{(P, P, P)} & 1,323 & 53.2\% \\
Astra-Only Veto (Fail) & \texttt{(F, P, P)} & 561 & 22.6\% \\
Other Single Veto (Fail) & 53 Fb, 34 Gm & 87 & 3.5\% \\
Lone Approval (Fail) & 103 Gm, 82 Fb, 19 As & 204 & 8.2\% \\
Unanimous Reject (Fail) & \texttt{(F, F, F)} & 312 & 12.5\% \\
\midrule
\textbf{Total Test-Passing} & & \textbf{2,487} & \textbf{100.0\%} \\
\bottomrule
\end{tabular}%
}
\caption{Vote breakdown across 2,487 test-passing patches for our three-family judge panel (GPT-6 Astra, Claude Fable 5.2, Gemini 4 Carbon).}
\label{tab:regimes}
\end{table}

\subsection{What Drives Judge Disagreements?}\label{sec:fable}

Examining the 852 split votes (Figure~\ref{fig:judges}b, Table~\ref{tab:regimes}) clarifies what separates strict and lenient reviewers. Across \textbf{561} single-judge vetoes (\texttt{F, P, P}), GPT-6 Astra rejects builds approved by both Fable 5.2 and Carbon, catching subtle semantic bugs that pass tests and slip past peers. On \texttt{dafny\#4342}, a C\# compiler refactor extracting an auto-reveal interface, Fable 5.2 and Carbon approved Terra's patch, whereas Astra spotted that \texttt{moduleDefinition.Visit(...)} returns a lazy \texttt{IEnumerable} left uniterated, turning traversal into a silent no-op. Conversely, Astra occasionally penalizes borderline scope choices on working code: on C++ graph-pass refactor \texttt{openvino\#19550}, Astra vetoed Carbon's patch over helper placement despite peer approval, setting a conservative maintainer bar.

Beyond 87 single-judge vetoes from Fable 5.2 and Carbon, the remaining \textbf{204} splits are lone approvals where two judges reject an incomplete or over-scoped patch and one lenient reviewer passes it (103 Carbon, 82 Fable 5.2, 19 Astra), including all 10 lone self-approvals from Fable 5.2 and Carbon. Requiring unanimous 3/3 agreement across all three model families filters out both lone rater leniency and subtle semantic regressions without needing human re-review on every run.

\section{Related Work}\label{sec:related}

\paragraph{Repository Coding and Refactoring Suites.}
Code benchmarks evolved from function generation~\citep{chen2021codex,austin2021mbpp,hendrycks2021apps,liu2023evalplus,jain2025livecodebench,zhuo2025bigcodebench} to repository bug fixing and migration~\citep{jimenez2024swebench,mundler2024swtbench,pan2025swegym,chen2026sweci,hong2026migration}, driving agents~\citep{yang2024sweagent,xia2024agentless,zhang2024autocoderover,wang2025openhands,xie2025swefixer} that fix failing tests. Prior refactoring suites~\citep{cordeiro2026refactoring} have narrower scopes (Appendix Table~\ref{tab:related_work}): synthetic Python in RefactorBench~\citep{gautam2025refactorbench}, rule-mined Java in SWE-Refactor~\citep{xu2026swerefactor,tsantalis2022refactoringminer}, and 70 tasks across 10 repos in SWE-Atlas~\citep{raghavendra2026sweatlas,scale2026sweatlasrelease}. \textsc{GoodCodeBench} spans 100 real PR reviews (91 repos, 13 languages), pairing tests with reference-patch grading and static metrics.

\paragraph{Code Review and LLM Judges.}
Field studies show human reviews target design and maintainability~\citep{bacchelli2013expectations,beller2014modern,bavota2015foureyes,sadowski2018modern,alomar2022refactoringreview,coelho2025qualitative}. Prior review datasets~\citep{tufano2021review,li2022codereviewer,zhou2023reviewautomation} score snippets by text overlap~\citep{ren2020codebleu,zhou2023codebertscore}. LLM judges~\citep{zheng2023judging,liu2023geval,kim2024prometheus2,tong2024codejudge,weyssow2026codeultrafeedback,tan2025judgebench} grade behavior, yet single judges favor their own family and verbosity~\citep{panickssery2024selfpref,dubois2024lengthcontrolled,wang2024fairjudge}, motivating a three-family panel grounded in the maintainer patch.

\paragraph{Test Oracles and Patch Overfitting.}
Incomplete test suites accept plausible patches that break intended behavior~\citep{barr2015oracle,qi2015patchcorrectness}, spurring test-generation suites~\citep{liu2023evalplus,mundler2024swtbench}. Maintainability review sharpens this gap: passing pre-review tests check only covered input-output cases, missing tight coupling, unhandled errors, and awkward APIs.

\section{Conclusion}\label{sec:conclusion}

While necessary for maintainable edits, passing existing tests is insufficient for real-world software engineering. \textsc{GoodCodeBench} evaluates 100 PR review tasks across 91 repositories and 13 languages via offline tests, static analysis, and a 3-family LLM panel. Across 2,700 runs of 27 models, 92.1\% pass tests, yet 46.8\% of green builds fail review, leaving 49.0\% unanimously resolved. Models at 95\%+ green builds resolve as few as 26\% to 40\% of reviews; even top models GPT-6.2 Astra (79\%), GPT-6.2 Sol (75\%), and Claude Fable 5.2 (72\%) still fail 18\% to 27\% of green builds. Dominant failures stem from partial edits, missed callers, and brittle workarounds that pass tests while violating codebase idioms. We release our benchmark, Docker images, evaluation tools, and run logs.\label{sec:end_main}

\section*{Limitations}\label{sec:limitations}

\paragraph{Localized Pull-Request Reviews versus Multi-Quarter Rewrites.}
Each task in \textsc{GoodCodeBench} models a single pull-request review comment or cohesive review round ($N=100$ across 91 repositories), where agents typically coordinate multi-file edits of moderate scale across call sites and tests while keeping existing public build targets intact. Focusing on self-contained pull-request revisions makes offline execution reproducible, yet this setting does not capture multi-month architectural migrations, major framework upgrades~\citep{hong2026migration}, database schema transitions, or breaking public API deprecations that require staged rollout plans, coordinated test-suite rewrites, and iterative design negotiation with project maintainers.

\paragraph{Incomplete Behavioral Coverage of Repository Tests.}
Even with native offline compilation and executed-test-count guards at Gate~1, repository unit and integration suites leave substantial branch, concurrency, and environment gaps~\citep{barr2015oracle}. On legacy tasks where full-repository builds are prohibitive, Gate~1 relies on focused package or micro-test suites instead of exhaustive end-to-end suites. While our three-family LLM judge panel catches recurring behavioral drift and newly introduced regressions across the 1,164 green builds that fail unanimous resolution (such as dropped remote-stream GTID warnings in \texttt{MariaDB\#3600} or missing wrapper equality in \texttt{ferveo\#139} or unbatched gossip frames in \texttt{rust-libp2p\#4811}), static code inspection cannot guarantee the absence of subtle race conditions, memory-model violations in C++ or Rust, or tail-latency regressions under production load. Combining review benchmarks with differential fuzzing or automated regression-test synthesis~\citep{liu2023evalplus,mundler2024swtbench} is a promising direction for future work.

\paragraph{Noise in Upstream Reference Patches and Thread Context.}
Our reference-guided judge panel supplies the upstream author's post-review patch exclusively to the evaluators to anchor repository-specific invariants and task scope, yielding a 49.0\% Resolved rate across all evaluated runs. Because open-source contributors frequently bundle unrelated cleanups, feature tweaks, or multi-commit edits into follow-up commits and clarify design premises in later thread replies, upstream diffs serve as imperfect proxies for minimal task scope. Although our rubric instructs judges to treat the human patch as one valid implementation and accept sound alternatives, stricter raters such as GPT-6 Astra (which accounts for 561 single-judge vetoes across Gate~1 green builds, as on Gemini 4 Carbon's diff in \texttt{openvino\#19550}) occasionally penalize candidates when upstream commits include auxiliary helper edits or implicit thread context. Curating isolated reference patches alongside complete review-thread clarifications would tighten grader precision further.

\paragraph{Judge Threshold Divergence Without Human Gold Labels.}
Across Gate~1 green builds, individual strict pass rates span 57.5\% to 82.0\% across the three judge families, producing split verdicts on roughly one third of compiling patches alongside mild self-preference among the two more permissive raters when evaluating their own outputs. Because \textsc{GoodCodeBench} does not collect multi-annotator human gold labels across every candidate diff, we cannot directly calibrate individual judge false-positive versus false-negative rates against ground-truth maintainer merge decisions. Enforcing unanimous three-judge agreement for our 49.0\% Resolved metric neutralizes single-family leniency and blocks isolated self-passes by requiring cross-family consensus before counting a patch as resolved. This design intentionally trades sensitivity on borderline-acceptable refactorings for high merge-readiness specificity; future work with maintainer-annotated calibration subsets could quantify exact human-panel concordance.

\section*{Ethical Considerations}\label{sec:ethics}

\paragraph{Open-Source Licensing and Attribution.}
All 100 tasks in \textsc{GoodCodeBench} are derived from 91 public GitHub repositories and pull requests distributed under permissive or standard open-source licenses (including MIT, Apache-2.0, and BSD-3-Clause). Task manifests preserve upstream repository identifiers, commit hashes, and license attribution, and our benchmark evaluation code and static analysis tools are publicly released under the MIT license for research use at \url{https://github.com/PeiYangLiu/GoodCodeBench}, alongside the 100-task execution environments hosted on Docker Hub at \url{https://hub.docker.com/r/ttv56/goodcodebench}.

\paragraph{Contributor Privacy and Isolated Execution Safety.}
Review prompts include technical code critiques stripped of personal contact details, and all 2,700 solver rollouts execute inside unprivileged Docker containers with external network access disabled (\texttt{network=none}) and Git remotes removed. Network isolation prevents autonomous agents from exfiltrating host data, querying live GitHub discussions, or issuing unintended external requests during code execution.

\paragraph{Compute Footprint and AI-Assistance Disclosure.}
Running 2,700 containerized agent rollouts across 27 models and evaluating green builds with a three-family LLM judge panel at maximum native reasoning effort requires substantial CPU and inference budgets. Our two-stage architecture avoids spending judge tokens on the 213 rollouts rejected deterministically at Gate~1, and we release all generated patches, test execution logs, static analysis outputs, and per-judge rationales so researchers can inspect failure modes and evaluate alternative grading rubrics without re-running container builds or model inference. In accordance with ACL policy on generative AI usage, large language models served as the evaluated coding agents and automated judges in our benchmark experiments, and generative AI assistants were used during manuscript preparation solely for language polishing and LaTeX formatting; the authors wrote all scientific content and verified all experimental statistics, code analyses, and citations directly against programmatic benchmark outputs.

\bibliography{references}

\clearpage
\appendix
\setcounter{dbltopnumber}{2}

\section{Benchmark Construction and Dataset Topography}
\label{app:construction}

\begin{figure*}[t]
    \centering
    \includegraphics[width=\textwidth]{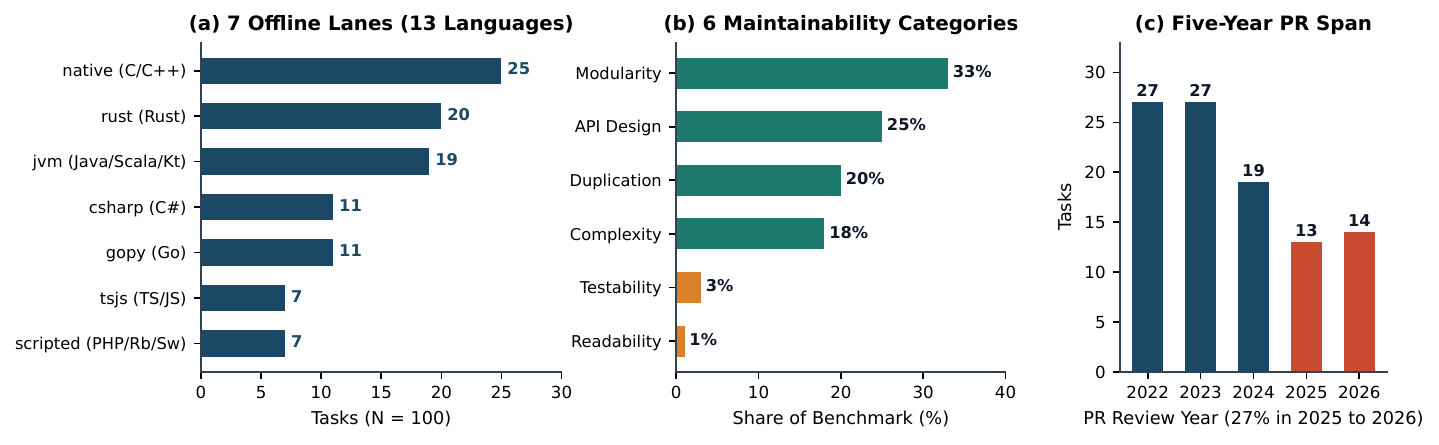}
    \caption{Topography of \textsc{GoodCodeBench} ($N=100$ tasks across 91 GitHub repositories and 100 pull requests). (a) Task distribution across seven network-isolated Docker execution lanes and 13 programming languages. (b) Breakdown across six maintainability categories (Modularity, API Design, Duplication, Complexity, Testability, and Readability). (c) Pull-request review timestamps from 2022 to 2026.}
    \label{fig:composition}
\end{figure*}

\paragraph{Mining and Verification Pipeline.}
\textsc{GoodCodeBench} isolates Pass-to-Pass maintainability engineering inside real open-source pull requests~\citep{bacchelli2013expectations,sadowski2018modern}. Candidate pull requests from 2022 to 2026 must contain a localized human review comment requesting structural improvement followed by author commits on the same pull request. For each candidate, we check out the pre-review commit $s$, package all build toolchains and dependency caches into a self-contained Docker image (published with pinned SHA-256 digests), and verify deterministic compilation and Pass-to-Pass test execution under \texttt{network=none}. Tasks that represent pure bug fixes, net-new end-user features, dependency version bumps, or mechanical formatting changes are excluded during screening so the benchmark focuses on structural design critiques~\citep{fowler1999refactoring,alomar2022refactoringreview}.

\paragraph{History Sanitization and Call-Site Sync Rules.}
Inside every task image and at container launch, \texttt{/opt/oracle} artifacts and Git remotes are removed and repository history after commit $s$ is stripped, leaving only the pre-review working tree and optional base-to-start pull-request diff context (\texttt{/tmp/pr-base-to-start.diff}). To block test-tampering shortcuts, standalone repository test files outside allowed scope are restored before test execution, and unauthorized out-of-scope edits fail Gate~1 ($S=0$). On 23 tasks where fulfilling the review requires updating method or constructor signatures called directly by existing unit tests (such as changing route-validator interfaces or extracted constructors), task manifests explicitly whitelist the affected test files for mechanical call-site and import synchronization while prohibiting test deletion or assertion weakening. Framework-specific log parsers verify executed test counts across Cargo, CTest, Go, Maven, Gradle, sbt, .NET, PHPUnit, pytest, and Bazel test suites.

\paragraph{Dataset Composition.}
Figure~\ref{fig:composition} summarizes all 100 tasks across 91 repositories, 100 distinct pull requests, 13 languages, and seven Docker lanes: \texttt{native} (25 tasks: 17 C++, 8 C/C++), \texttt{rust} (20 Rust), \texttt{jvm} (19 tasks: 9 Java, 8 Scala, 2 Kotlin), \texttt{csharp} (11 C\#), \texttt{gopy} (11 Go), \texttt{tsjs} (7 tasks: 5 TypeScript, 2 JavaScript), and \texttt{scripted} (7 tasks: 5 PHP, 1 Ruby, 1 Swift). Across the six maintainability categories, tasks span Modularity (33), API Design (25), Duplication (20), Complexity (18), Testability (3), and Readability (1). Source review comments have a median length of 322.5 characters (IQR 426.0) and span 2022 (27), 2023 (27), 2024 (19), 2025 (13), and 2026 (14).

\section{Execution Pipeline, Prompts, and Judge Calibration}
\label{app:protocol_details}

\subsection{Offline Solver Prompt and Container Contract}
\label{app:agent_prompt}

All 27 evaluated models (nineteen proprietary across OpenAI, Anthropic, xAI, Google, Qwen, and Z.ai alongside eight open-weight releases) run inside \texttt{network=none} Docker containers via \texttt{mini-swe-agent} at each model's highest natively supported reasoning setting and full context/output budgets: \texttt{reasoning\_effort=max} (128k output, 1.05M context) on GPT-6.3 Astra, GPT-6.2 Astra, GPT-6.2 Sol, GPT-6.1 Terra, GPT-6 Astra, GPT-6.1 Sol, and GPT-6 Luna; \texttt{effort=max} (adaptive thinking, 128k output, 1M context) on Claude Fable 5.2, Claude Sonnet 5.6, Claude Opus 5.6, Claude Opus 5.5, and Claude Sonnet 5.5; \texttt{reasoning\_effort=xhigh} (highest supported tier, no \texttt{max} tier) on Gemini 4 Neon (128k output, 1M context), Gemini 4 Hydrogen (65k output, 1M context), and Grok-4.7 (128k output); \texttt{reasoning\_effort=high} (64k--65k output, 1M context; highest supported tier, as neither model exposes a \texttt{max} tier) on Gemini 4 Carbon and Gemini 3.8 Flash; \texttt{reasoning\_effort=max} (131k output, 1M context) on Qwen4-Max, Qwen3.8-2.4T-A95B, and GLM-5.4; \texttt{reasoning\_effort=max} (128k output, 1M context) on DeepSeek-V4.1-Flash-1214 and Kimi-K3.1-Pro; \texttt{reasoning\_effort=max} (65k output) on DeepSeek-V4.1-Flash-1017, Kimi-K3, and GLM-5.3; native highest-effort thinking (default \texttt{xhigh} with \texttt{enable\_thinking=true}, 65k output) on Qwen3.8-27B; and native multi-turn thinking enabled via \texttt{enable\_thinking=true} in chat template parameters (65k output) on Gemma-4-31B-IT. Solvers receive the standardized reference-blind prompt below:

\begin{center}
\fbox{\begin{minipage}{0.95\columnwidth}\footnotesize\ttfamily
Repository: \{repo\} \quad Start commit: \{start\_sha\}\\
Review category: \{category\}\\
Reviewed file: \{path\} (line \{calibrated\_line\})\\
Environment: \{environment\_hint\}\\
Pull Request Title: \{pr\_title\}\\
Pull Request Context: \{pr\_body\}\\
Pre-review PR diff: /tmp/pr-base-to-start.diff\\
Reviewed Diff Hunk:\\
\{diff\_hunk\}\\[3pt]
Review Request:\\
\{task\_instruction\}\\[3pt]
Instructions:\\
- Implement the requested maintainability refactoring while preserving runtime behavior.\\
- Cross-file refactoring and new production helpers are allowed within: \{allowed\_files\}.\\
- \{test\_scope\_rule\}\\
- Verify compilation and relevant tests locally inside /workspace, then leave uncommitted edits in /workspace.
\end{minipage}}
\end{center}

\subsection{Grader-Only Reference Evidence and Rubric}
\label{app:judge_prompt}

For every rollout that clears Gate~1 ($C=1$, 2,487 patches out of 2,700 rollouts across the 27 models), the host grader constructs a model-anonymized JSON evidence packet containing: (1) task metadata and the verbatim review request; (2) pre-review target and modified sibling source files; (3) exact saved source changes; (4) verified Gate~1 test outcome, test-suite kind, and executed-test counts; (5) extracted definitions of unmodified repository callers referencing changed symbols; and (6) \texttt{human\_reference\_patch}, loaded strictly on the host grader outside solver containers. All three independent frontier judge families on the reference-guided judge panel run at their highest natively supported reasoning tier (GPT-6 Astra at \texttt{max}, Claude Fable 5.2 at \texttt{max}, and Gemini 4 Carbon at \texttt{high}, its highest available tier) and return structured JSON under the defect-auditing contract below:

\begin{center}
\fbox{\begin{minipage}{0.95\columnwidth}\footnotesize\ttfamily
Judge the candidate strictly on its software-engineering merits against the review request.\\
- Reference rule: human\_reference\_patch is the upstream author's follow-up edit, supplied solely as a non-exclusive scope and completeness reference.\\
- Alternative designs: Do not fail a candidate because its naming, helper boundaries, or structure differ from human\_reference\_patch, provided it satisfies the review request, preserves tested and untested behavior, and introduces no regressions.\\
- Scope boundary: Do not invent extra requirements outside the review comment that the upstream follow-up left unchanged.\\
- Strict fail bar: Audit the diff and unmodified\_caller\_files for defects. If the candidate misses core review requirements (including callers or edge paths handled upstream), breaks callers, drops guards or error handling, leaves half-applied refactoring, or adds regressions, return decision="fail" even when tests pass.\\[3pt]
Output JSON: \{decision: "pass"|"fail", fulfills\_review: bool, behavior\_preserved: bool, substantive\_improvement: bool, no\_regression: bool, quality\_score\_1\_to\_5: int, confidence: float, reason: string\}
\end{minipage}}
\end{center}

\section{Extended Qualitative Case Studies}
\label{app:case_studies}

\paragraph{1. \texttt{MariaDB\#3600} (C++, API Design): Local-Only Tests Masking Lost Remote and Early-Stop Warnings.}
In \texttt{mysqlbinlog}, unreached \texttt{stop-position} GTID warnings had been folded into \texttt{Binlog\_gtid\_state\_validator::\allowbreak report()}, coupling state-audit reporting with boundary checks. The reviewer requested moving stop-position verification out of \texttt{report()} into a dedicated \texttt{const} query method on the validator so \texttt{mysqlbinlog.cc} could drive its own warning output. GPT-6.1 Terra and GPT-6.1 Sol (alongside GPT-6 Luna) introduced \texttt{has\_reached\_gtid()}, removed stop-GTID parameters from \texttt{report()}, and wired the check across final local EOF, remote binlog dumps in \texttt{dump\_remote\_log\_entries()}, and early-stop exit paths, resolving the task. Gemini 4 Carbon, Claude Fable 5.2, and GPT-6 Astra (alongside Grok-4.7) designed clean validator APIs and passed the local-file \texttt{mtr} test suite at Gate~1, yet placed the caller-side \texttt{has\_reached\_gtid()} check exclusively inside \texttt{dump\_local\_log\_entries()} at final local EOF. Because Gate~1 tests exercised only local binary logs, the missing checks on remote dumps and early-stop exits went undetected by execution, and the review panel rejected these patches. Kimi-K3 gated its stop check on EOF of the final log file and missed early-termination exits such as \texttt{--stop-datetime}, failing review as well.

\paragraph{2. \texttt{cargo-contract\#1213} (Rust, API Design) and \texttt{metals\#5982} (Scala, Duplication): Stopping Halfway Through Caller Separation.}
In \texttt{cargo-contract\#1213}, the reviewer asked to separate reusable library execution in \texttt{contract-extrinsics} from CLI formatting by returning structured data and letting \texttt{cargo-contract} handle terminal output. Claude Fable 5.2 (alongside Gemini 4 Carbon) stripped terminal printing from both dry-run helpers and \texttt{InstantiateExec}, returning structured results and moving all console formatting into CLI command handlers to resolve the task. GPT-6.1 Sol refactored the dry-run helper structs and passed Cargo tests at Gate~1, yet stopped halfway while leaving \texttt{InstantiateExec::\allowbreak display\_result} and \texttt{InstantiateDryRunResult::\allowbreak print} writing directly to stdout inside \texttt{contract-extrinsics}, failing review across the panel. A parallel partial migration appeared on \texttt{metals\#5982}, where the reviewer requested consolidating duplicated interactive semanticdb fallback lookups across definition, hover, and completion providers. GPT-6.1 Terra centralized the shared lookup path across every call site and resolved the task, whereas GPT-6 Astra and GPT-6.1 Sol extracted a helper for only a subset of callers while leaving duplicated fallback branches intact elsewhere, passing sbt tests at Gate~1 before failing review.

\paragraph{3. \texttt{ferveo\#139} (Rust/Python, API Design): Cached Test Singletons Hiding Missing Value Equality and Hashing.}
In \texttt{ferveo}'s PyO3 bindings, \texttt{FerveoVariant} wrapped an internal Rust enum for Python callers, and the reviewer asked to simplify its construction and Python-facing representation without breaking value semantics. GPT-6.1 Terra and GPT-6.1 Sol implemented \texttt{PartialEq}/\texttt{Eq} on the Rust wrapper alongside \texttt{\_\_richcmp\_\_} and \texttt{\_\_hash\_\_} on \texttt{\#[pyclass] FerveoVariant}, ensuring that distinct Python instances representing the same cryptographic variant compared equal and hashed identically in dictionaries and sets. GPT-6 Astra refactored the \texttt{\#[pyclass]} wrapper cleanly and passed the pytest suite at Gate~1, yet omitted \texttt{PartialEq}/\texttt{Eq} as well as \texttt{\_\_richcmp\_\_} and \texttt{\_\_hash\_\_}. Without those methods, PyO3 fell back to pointer-identity comparison; Gate~1 tests stayed green only because test fixtures reused cached singleton attributes, and the review panel rejected the patch for breaking value equality and hashability on freshly constructed instances.

\paragraph{4. \texttt{rust-libp2p\#4811} (Rust, Complexity) and \texttt{ci-dokumentor\#186} (TypeScript, Duplication): Collateral Regressions from Over-Refactoring.}
In \texttt{libp2p-gossipsub} (\texttt{rust-libp2p\#4811}), the reviewer asked to remove nested \texttt{Vec} allocations from \texttt{RpcOut::\allowbreak Subscriptions(\allowbreak Vec<\allowbreak Subscription>)} and emit individual outbound events instead. GPT-6.1 Terra, GPT-6 Luna, and DeepSeek-V4.1-Flash-1017 converted \texttt{RpcOut::\allowbreak Subscriptions} into singular \texttt{RpcOut::\allowbreak Subscription(\allowbreak Subscription)}, updated subscribe, unsubscribe, peer-connection initialization, and protobuf encoding, and resolved the task. Claude Fable 5.2, GPT-6 Astra, and GPT-6.1 Sol went beyond the subscription request and also flattened \texttt{RpcOut::\allowbreak Control(\allowbreak Vec<\allowbreak ControlAction>)} into individual control events. Existing Cargo unit tests stayed green, yet all three patches failed review because \texttt{flush\_control\_pool} began transmitting each \texttt{IHAVE} announcement in a separate message frame instead of batching multi-topic control gossip per peer. On \texttt{ci-dokumentor\#186}, where the reviewer requested deduplicating CLI option validation helpers, Claude Fable 5.2, GPT-6 Astra, and GPT-6.1 Sol consolidated the shared validator logic while preserving multi-error aggregation across option batches. Gemini 4 Carbon extracted a shared helper that threw on the first invalid flag instead of collecting batch validation errors, passing existing unit tests at Gate~1 before failing review for regressing CLI diagnostics.

\paragraph{5. Cross-Caller Completeness, Alternative Designs, and Veto Boundaries (\texttt{llama.cpp\#32669}, \texttt{scala-js\#4652}, \texttt{typedb\#6632}, \texttt{iroha\#2582}, \texttt{dafny\#4342}, \texttt{openvino\#19550}).}
Our grading rubric pairs the grader-only upstream human patch with explicit instructions separating behavioral completeness from superficial structural similarity. On \texttt{llama.cpp\#32669}, patches from GPT-6.1 Terra, GPT-6.1 Sol, Grok-4.7, Gemini 4 Carbon, and Kimi-K3 read cleanly at the local diff level yet fail review across the panel because the upstream patch exposes missed callers (such as \texttt{build\_moe\_ffn} and MoE/output routers); incomplete cross-caller migrations similarly separate resolved patches from rejected patches on \texttt{scala-js\#4652}, which is resolved by GPT-6.1 Terra, Claude Fable 5.2, GPT-6 Astra, GPT-6.1 Sol, and Gemini 4 Carbon while Kimi-K3 fails review for leaving an unmigrated call site. Conversely, the rubric's non-exclusive design clause permits alternative module layouts and symbol names that satisfy every review requirement, allowing valid structural decompositions to pass review on \texttt{typedb\#6632} (for GPT-6.1 Sol and Kimi-K3) and \texttt{iroha\#2582} (for Claude Fable 5.2 and Kimi-K3) despite diverging in file organization from the maintainer commit. Finally, \texttt{dafny\#4342} and \texttt{openvino\#19550} illustrate single-judge veto boundaries: on \texttt{dafny\#4342}, GPT-6.1 Terra extracts \texttt{ICanAutoReveal} and satisfies Claude Fable 5.2 and Gemini 4 Carbon, yet fails review when the GPT-6 Astra judge catches that \texttt{moduleDefinition.Visit(...)} returns a lazy C\# \texttt{IEnumerable} discarded without enumeration; on \texttt{openvino\#19550}, Claude Fable 5.2, GPT-6.1 Terra, and GPT-6 Astra resolve the task, whereas Gemini 4 Carbon fails review under a helper-scope veto from the GPT-6 Astra judge.

\subsection{Generational Non-Monotonicity: GPT-6.2 Astra vs.\ GPT-6.3 Astra}
\label{app:generational}

\begin{table}[t]
\centering
\footnotesize
\setlength{\tabcolsep}{3.6pt}
\renewcommand{\arraystretch}{1.04}
\resizebox{\columnwidth}{!}{%
\begin{tabular}{@{}lrrr@{}}
\toprule
\textbf{Dimension} & \textbf{GPT-6.2 Astra} & \textbf{GPT-6.3 Astra} & \textbf{Delta / Test} \\
\midrule
Gate 1 ($C$) / Test Fails & 96 / 3 & 94 / 5 & $-2$ / $+2$ \\
Resolved (3/3) / Res.\ / $C$ & \textbf{79\%} / 82.3\% & 67\% / 71.3\% & $-12$ pt ($p=0.017^*$) \\
Majority ($\ge$2/3) / LOFO & 94\% / 93 & 88\% / 87 & $-6$ pt / $-6$ \\
Judge Pass (As / Fb / Gm) & 83.3 / 97.9 / 97.9\% & 73.4 / 94.7 / 94.7\% & all 3 lower \\
\midrule
\texttt{no\_regression} fail ($C=1$) & 15.6\% (15/96) & 25.5\% (24/94) & $+9.9$ pp ($p=0.049$) \\
\texttt{behavior\_preserved} fail & 15.6\% (15/96) & 24.5\% (23/94) & $+8.9$ pp \\
\texttt{fulfills\_review} fail & 8.3\% (8/96) & 13.8\% (13/94) & $+5.5$ pp \\
\midrule
Native C/C++ / Rust / Go & 88.0 / 80.0 / 72.7\% & 68.0 / 60.0 / 45.5\% & $-20$ / $-20$ / $-27$ pt \\
JVM / C\# / TS-JS & 89.5 / 54.5 / 57.1\% & 89.5 / 54.5 / 71.4\% & $0$ / $0$ / $+14$ pt \\
Complexity Category ($n=18$) & 100.0\% & 77.8\% & $-22.2$ pt \\
\midrule
Static $\Delta\mathrm{CC}_{\max}$ / $\Delta\mathrm{NLOC}_{\max}$ & $-1.84$ / $-10.78$ & $-1.48$ / $-8.69$ & shallower cuts \\
Median Rollout Steps ($n=100$) & 25.5 & 33.0 & $+29\%$ ($p=1.4\times 10^{-7}$) \\
Median Total Reasoning Tok. & 21.3k & 21.9k & $+3\%$ ($p=0.080$) \\
Median Reasoning Tok. / Turn & 752 & 632 & $-16\%$ ($p=0.0011$) \\
\bottomrule
\end{tabular}%
}
\caption{Paired comparison of GPT-6.2 Astra and GPT-6.3 Astra across all 100 tasks ($^*$unadjusted exact McNemar $p=0.017$; $p_{\mathrm{Holm}}=1.0$ across 351 pairs). \texttt{no\_regression} paired McNemar $p=0.049$ is over the $n=93$ common Gate~1 green builds; rollout comparisons use two-sided paired Wilcoxon tests.}
\label{tab:gen_regression}
\end{table}

Table~\ref{tab:gen_regression} decomposes why GPT-6.3 Astra trails GPT-6.2 Astra by 12 points (17 vs.\ 5 discordant wins; 62 both resolved, 16 both unresolved). Although the 351-pair Holm-Bonferroni correction renders the headline gap non-significant ($p_{\mathrm{Holm}}=1.0$, raw $p=0.017$), the direction is uniform across Gate~1 execution, non-OpenAI LOFO (93 vs.\ 87), all three judge families, and all four deterministic Axis~3 metrics.

Inspection of the 17 tasks resolved exclusively by GPT-6.2 Astra pinpoints three converging factors. First, three failures occur deterministically at Gate~1 (two build/test breakages on \texttt{PrestaShop\#29951} and \texttt{weave-gitops-enterprise\#3371}, plus one out-of-scope test edit on \texttt{openthread\#8966}). Second, among the 14 Gate~2 rejections, 12 stem from concrete untested-path invariant regressions rather than stylistic disagreement: on \texttt{rip-sim\#53} (0/3 unanimous reject), GPT-6.2 Astra preserves already-fetched fall-through instructions in decode, whereas GPT-6.3 Astra's unconditional fetch-stage check triggers spurious pipeline flushes on every not-taken branch; on \texttt{dafny\#4342}, GPT-6.3 Astra discards the lazy \texttt{IEnumerable} returned by \texttt{moduleDefinition.Visit(...)}, turning the rewriter into a silent no-op; on \texttt{mqt-core\#752}, GPT-6.2 Astra confines inverse-DCX reordering to an owned local copy whereas GPT-6.3 Astra mutates the caller's target vector in-place; and on \texttt{jsonrpsee\#831}, GPT-6.3 Astra invokes Tower's \texttt{on\_request} synchronously before cloning inner state, altering per-request middleware lifecycle (similar guard-ordering, serialization, or edge-case regressions appear on \texttt{hermes\#1989}, \texttt{arrow-rs\#6637}, \texttt{duckdb\#28206}, \texttt{asterinas\#512}, \texttt{tidb\#65532}, \texttt{metals\#5982}, \texttt{thunderid\#958}, and \texttt{vector\#18929}). Third, trajectory telemetry shows a shift toward finer-grained edit-and-retest iteration: GPT-6.3 Astra uses 29\% more median turns (33.0 vs.\ 25.5, $p=1.4\times 10^{-7}$; more turns on 14 of the 17 discordant tasks) with nearly identical total reasoning budget (21.9k vs.\ 21.3k tokens), reducing per-turn reasoning depth by 16\% (632 vs.\ 752 tokens/turn, $p=0.0011$; lower on 13 of 17 discordant tasks). Losses concentrate almost entirely in systems lanes with subtle state and memory invariants---Native C/C++ ($-20$ pt), Rust ($-20$ pt), and Go ($-27$ pt)---while JVM, C\#, and TS/JS stay flat or improve.

A parallel yet distinct trajectory appears within Anthropic's lineup: Claude Opus 5.5 (58\%) and Claude Sonnet 5.5 (44\%) trail Claude Fable 5.2 (72\%) primarily because they proactively create or modify prohibited unit-test files despite explicit prompt instructions (8 scope failures on Opus 5.5 and 13 on Sonnet 5.5, versus 2 on Fable 5.2; on the 86 common green builds, Opus 5.5 vs.\ Fable 5.2 narrows to 66.3\% vs.\ 70.9\%). The subsequent 5.6 generation largely resolves this scope regression: Claude Sonnet 5.6 eliminates scope failures entirely (0 vs.\ 13, Gate~1 99 vs.\ 83) and gains $+24$ points to 68\% (30 vs.\ 6 discordant wins, exact McNemar $p=7.0\times 10^{-5}$, $p_{\mathrm{Holm}}=0.015$, while also rising from 53.7\% to 68.3\% on the 82 common green builds), and Claude Opus 5.6 halves scope failures to 4 with zero test breakages, rising $+9$ points to 67\% (71.3\% vs.\ Fable 5.2's 72.3\% on the 94 common green builds). Notably, Claude Opus 5.6 clears builds and tests on all 100 tasks (0 test breakages vs.\ 1 on Sonnet 5.6) and slightly leads Sonnet 5.6 on Gate~1 conversion (69.8\% vs.\ 68.7\%) as well as on the 95 common green builds (66 vs.\ 64); its 1-point headline gap stems solely from its 4 prohibited test-file edits (all passing tests, all 4 resolved by Sonnet 5.6). Conversely, on Google's line, Gemini 4 Hydrogen (49\%) trails Gemini 4 Neon (54\%, 9 vs.\ 14 discordant wins, $p=0.405$) despite matching its 97 green builds. Together, these releases highlight complementary Pass-to-Pass failure modes that Fail-to-Pass benchmarks do not penalize: reactive refactoring that erodes untested invariants, and over-eager test creation that violates scope boundaries.

\section{Complete Stage-Wise Results, Judge Panel Breakdown, and Pairwise Tests}
\label{app:full_contingency}
\label{app:paired}

\begin{table*}[t]
\centering
\footnotesize
\setlength{\tabcolsep}{4.6pt}
\renewcommand{\arraystretch}{1.04}
\resizebox{\textwidth}{!}{%
\begin{tabular}{@{}rlrrrrrrrrr@{}}
\toprule
\textbf{\#} & \textbf{Model} & \textbf{Runs} & \textbf{Gate 1 ($C$)} & \textbf{Abort} & \textbf{Scope Fail} & \textbf{Test Fail} & \textbf{Resolved (3/3)} & \textbf{95\% CI} & \textbf{Res.\ / $C$} & \textbf{LOFO} \\
\midrule
1 & GPT-6.2 Astra & 100 & 96 & 0 & 1 & 3 & \textbf{79} & [71, 87] & \textbf{82.3\%} & \textbf{93} \\
2 & GPT-6.2 Sol & 100 & 95 & 0 & 1 & 4 & 75 & [66, 83] & 78.9\% & 88 \\
3 & Claude Fable 5.2 & 100 & 98 & 0 & 2 & 0 & 72 & [63, 81] & 73.5\% & 72 \\
4 & GPT-6.1 Terra & 100 & 98 & 0 & 2 & 0 & 71 & [62, 80] & 72.4\% & 82 \\
5 & GPT-6 Astra & 100 & 97 & 0 & 0 & 3 & 70 & [61, 79] & 72.2\% & 84 \\
6 & GPT-6.1 Sol & 100 & 97 & 1 & 0 & 2 & 69 & [60, 78] & 71.1\% & 84 \\
7 & Claude Sonnet 5.6 & 100 & 99 & 0 & 0 & 1 & 68 & [59, 77] & 68.7\% & 69 \\
8 & Claude Opus 5.6 & 100 & 96 & 0 & 4 & 0 & 67 & [58, 76] & 69.8\% & 68 \\
9 & GPT-6.3 Astra & 100 & 94 & 0 & 1 & 5 & 67 & [58, 76] & 71.3\% & 87 \\
10 & Claude Opus 5.5 & 100 & 88 & 0 & 8 & 4 & 58 & [48, 67] & 65.9\% & 58 \\
11 & Gemini 4 Neon & 100 & 97 & 0 & 1 & 2 & 54 & [44, 64] & 55.7\% & 54 \\
12 & Gemini 4 Hydrogen & 100 & 97 & 0 & 1 & 2 & 49 & [40, 59] & 50.5\% & 49 \\
13 & Grok-4.7 & 100 & 94 & 0 & 3 & 3 & 49 & [39, 59] & 52.1\% & 49 \\
14 & Gemini 4 Carbon & 100 & 96 & 0 & 0 & 4 & 46 & [36, 56] & 47.9\% & 46 \\
15 & Qwen4-Max & 100 & 99 & 0 & 0 & 1 & 46 & [36, 56] & 46.5\% & 46 \\
16 & Claude Sonnet 5.5 & 100 & 83 & 0 & 13 & 4 & 44 & [34, 54] & 53.0\% & 44 \\
17 & Kimi-K3.1-Pro$^*$ & 100 & 97 & 0 & 0 & 3 & 41 & [31, 51] & 42.3\% & 41 \\
18 & GPT-6 Luna & 100 & 96 & 0 & 2 & 2 & 40 & [30, 50] & 41.7\% & 61 \\
19 & Qwen3.8-2.4T-A95B$^*$ & 100 & 92 & 0 & 7 & 1 & 38 & [29, 48] & 41.3\% & 38 \\
20 & Kimi-K3$^*$ & 100 & 93 & 0 & 4 & 3 & 38 & [29, 48] & 40.9\% & 38 \\
21 & DeepSeek-V4.1-Flash-1214$^*$ & 100 & 95 & 0 & 3 & 2 & 34 & [25, 43] & 35.8\% & 34 \\
22 & GLM-5.4 & 100 & 87 & 0 & 9 & 4 & 33 & [24, 42] & 37.9\% & 33 \\
23 & GLM-5.3$^*$ & 100 & 78 & 5 & 13 & 4 & 33 & [24, 42] & 42.3\% & 33 \\
24 & DeepSeek-V4.1-Flash-1017$^*$ & 100 & 96 & 0 & 2 & 2 & 28 & [20, 37] & 29.2\% & 28 \\
25 & Gemini 3.8 Flash & 100 & 97 & 0 & 0 & 3 & 26 & [18, 35] & 26.8\% & 27 \\
26 & Qwen3.8-27B$^*$ & 100 & 75 & 22 & 1 & 2 & 24 & [16, 33] & 32.0\% & 24 \\
27 & Gemma-4-31B-IT$^*$ & 100 & 57 & 0 & 5 & 38 & 4 & [1, 8] & 7.0\% & 4 \\
\midrule
 & \textbf{Total (2,700)} & \textbf{2,700} & \textbf{2,487} & \textbf{28} & \textbf{83} & \textbf{102} & \textbf{1,323} & & \textbf{53.2\%} & \\
\bottomrule
\end{tabular}%
}
\caption{Complete stage-wise funnel across all 2,700 container rollouts from 27 models on \textsc{GoodCodeBench} ($N=100$ tasks per model; $^*$ denotes open-weight models). Gate~1 failures ($213$ total) partition cleanly into 28 non-submissions or aborts, 83 empty or out-of-scope diffs, and 102 compile or test breakages ($\text{Gate~1} + \text{Abort} + \text{Scope Fail} + \text{Test Fail} = 100$ per row). \textbf{Resolved (3/3)} counts rollouts clearing both Gate~1 and unanimous approval from the three-family LLM judge panel; \textbf{Res.\ / $C$} reports the resolution rate conditioned on clearing Gate~1; \textbf{LOFO} reports unanimous resolution across non-same-vendor judges, matching Table~\ref{tab:leaderboard_main}.}
\label{tab:main}
\end{table*}

\begin{table*}[t]
\centering
\footnotesize
\setlength{\tabcolsep}{4.4pt}
\renewcommand{\arraystretch}{1.04}
\resizebox{\textwidth}{!}{%
\begin{tabular}{@{}lrrrrrrrr@{}}
\toprule
\textbf{Model} & \textbf{$C=1$} & \textbf{Resolved (3/3)} & \textbf{1-Judge Veto} & \textbf{Lone App.} & \textbf{0/3 Reject} & \textbf{GPT-6 Astra} & \textbf{Claude Fable 5.2} & \textbf{Gemini 4 Carbon} \\
\midrule
GPT-6.2 Astra & 96 & 79 & 15 & 1 & 1 & 80 (83.3\%) & 94 (97.9\%) & 94 (97.9\%) \\
GPT-6.2 Sol & 95 & 75 & 17 & 2 & 1 & 80 (84.2\%) & 90 (94.7\%) & 91 (95.8\%) \\
Claude Fable 5.2 & 98 & 72 & 22 & 4 & 0 & 73 (74.5\%) & 98 (100.0\%) & 93 (94.9\%) \\
GPT-6.1 Terra & 98 & 71 & 20 & 6 & 1 & 81 (82.7\%) & 86 (87.8\%) & 92 (93.9\%) \\
GPT-6 Astra & 97 & 70 & 18 & 4 & 5 & 74 (76.3\%) & 88 (90.7\%) & 88 (90.7\%) \\
GPT-6.1 Sol & 97 & 69 & 20 & 3 & 5 & 74 (76.3\%) & 89 (91.8\%) & 87 (89.7\%) \\
Claude Sonnet 5.6 & 99 & 68 & 29 & 1 & 1 & 71 (71.7\%) & 97 (98.0\%) & 95 (96.0\%) \\
Claude Opus 5.6 & 96 & 67 & 27 & 2 & 0 & 71 (74.0\%) & 94 (97.9\%) & 92 (95.8\%) \\
GPT-6.3 Astra & 94 & 67 & 21 & 4 & 2 & 69 (73.4\%) & 89 (94.7\%) & 89 (94.7\%) \\
Claude Opus 5.5 & 88 & 58 & 23 & 6 & 1 & 59 (67.0\%) & 86 (97.7\%) & 81 (92.0\%) \\
Gemini 4 Neon & 97 & 54 & 37 & 4 & 2 & 55 (56.7\%) & 91 (93.8\%) & 94 (96.9\%) \\
Gemini 4 Hydrogen & 97 & 49 & 31 & 14 & 3 & 52 (53.6\%) & 81 (83.5\%) & 90 (92.8\%) \\
Grok-4.7 & 94 & 49 & 23 & 9 & 13 & 51 (54.3\%) & 73 (77.7\%) & 78 (83.0\%) \\
Gemini 4 Carbon & 96 & 46 & 37 & 9 & 4 & 48 (50.0\%) & 84 (87.5\%) & 89 (92.7\%) \\
Qwen4-Max & 99 & 46 & 28 & 10 & 15 & 51 (51.5\%) & 76 (76.8\%) & 77 (77.8\%) \\
Claude Sonnet 5.5 & 83 & 44 & 32 & 4 & 3 & 45 (54.2\%) & 78 (94.0\%) & 77 (92.8\%) \\
Kimi-K3.1-Pro$^*$ & 97 & 41 & 30 & 8 & 18 & 48 (49.5\%) & 70 (72.2\%) & 73 (75.3\%) \\
GPT-6 Luna & 96 & 40 & 29 & 11 & 16 & 50 (52.1\%) & 67 (69.8\%) & 72 (75.0\%) \\
Qwen3.8-2.4T-A95B$^*$ & 92 & 38 & 26 & 10 & 18 & 40 (43.5\%) & 71 (77.2\%) & 65 (70.7\%) \\
Kimi-K3$^*$ & 93 & 38 & 24 & 6 & 25 & 39 (41.9\%) & 64 (68.8\%) & 65 (69.9\%) \\
DeepSeek-V4.1-Flash-1214$^*$ & 95 & 34 & 26 & 17 & 18 & 41 (43.2\%) & 59 (62.1\%) & 71 (74.7\%) \\
GLM-5.4 & 87 & 33 & 23 & 16 & 15 & 36 (41.4\%) & 65 (74.7\%) & 60 (69.0\%) \\
GLM-5.3$^*$ & 78 & 33 & 23 & 9 & 13 & 34 (43.6\%) & 60 (76.9\%) & 60 (76.9\%) \\
DeepSeek-V4.1-Flash-1017$^*$ & 96 & 28 & 30 & 16 & 22 & 39 (40.6\%) & 57 (59.4\%) & 64 (66.7\%) \\
Gemini 3.8 Flash & 97 & 26 & 16 & 14 & 41 & 33 (34.0\%) & 41 (42.3\%) & 50 (51.5\%) \\
Qwen3.8-27B$^*$ & 75 & 24 & 13 & 12 & 26 & 28 (37.3\%) & 42 (56.0\%) & 40 (53.3\%) \\
Gemma-4-31B-IT$^*$ & 57 & 4 & 8 & 2 & 43 & 7 (12.3\%) & 10 (17.5\%) & 13 (22.8\%) \\
\midrule
\textbf{Total ($C=1$)} & \textbf{2,487} & \textbf{1,323} & \textbf{648} & \textbf{204} & \textbf{312} & \textbf{1,429 (57.5\%)} & \textbf{2,000 (80.4\%)} & \textbf{2,040 (82.0\%)} \\
\bottomrule
\end{tabular}%
}
\caption{Reference-guided three-family LLM judge panel vote distribution across all 2,487 Gate~1 green builds ($^*$ denotes open-weight models). Every green build receiving fewer than three approvals ($648 + 204 + 312 = 1{,}164$) is a failed rollout in the Green-Test Trap.}
\label{tab:joint}
\end{table*}

\begin{figure*}[t]
\centering
\includegraphics[width=\textwidth]{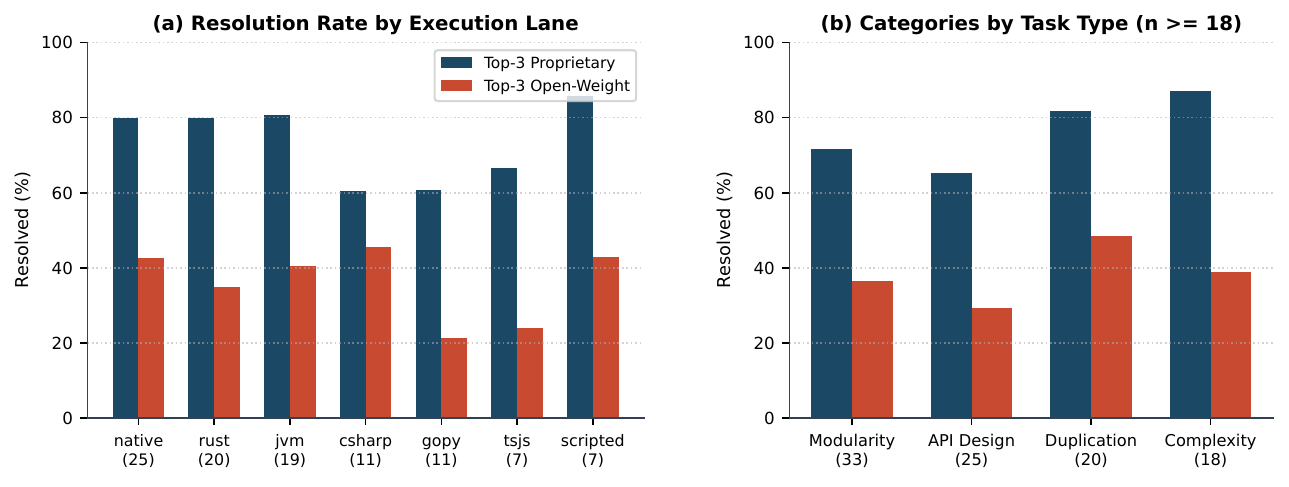}
\caption{Stratified \textbf{Resolved (\%)} rates across the seven offline Docker execution lanes and the four maintainability categories with $n \ge 18$ (Modularity, API Design, Duplication, and Complexity), comparing the top three proprietary models (GPT-6.2 Astra, GPT-6.2 Sol, Claude Fable 5.2) against the top three open-weight models (Kimi-K3.1-Pro, Qwen3.8-2.4T-A95B, Kimi-K3).}
\label{fig:strata}
\end{figure*}

\begin{figure*}[t]
\centering
\includegraphics[width=\textwidth]{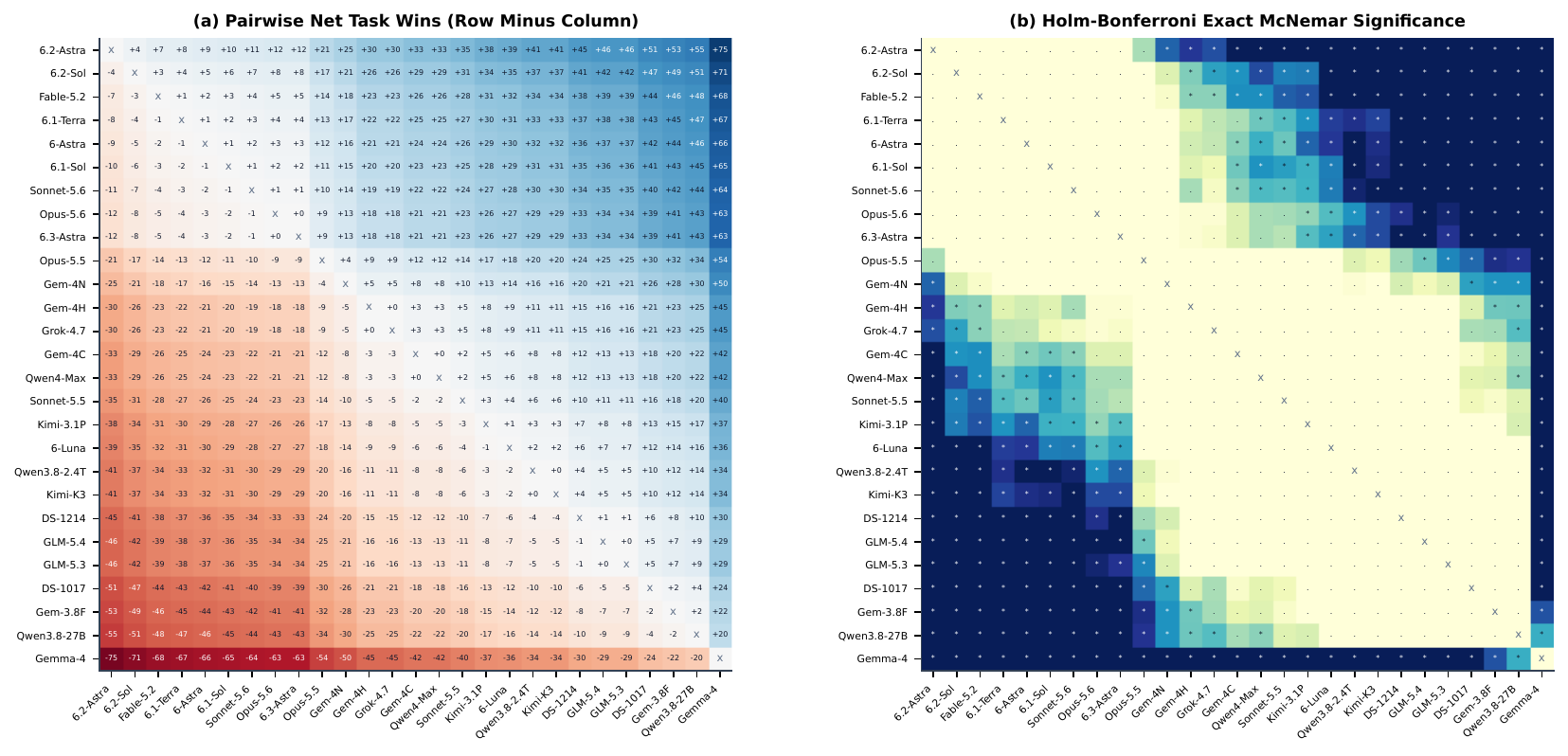}
\caption{Pairwise task-level comparisons across all 27 models ($351$ pairs) on \textbf{Resolved}: (a) Pairwise net discordant task wins (row model minus column model) and (b) Holm-Bonferroni adjusted exact McNemar significance ($^*$ denotes $p_{\mathrm{Holm}} < 0.05$, with 155 of 351 pairs significant).}
\label{fig:mcnemar_full}
\end{figure*}

Tables~\ref{tab:main} and~\ref{tab:joint} detail the stage-wise evaluation funnel and judge-vote breakdown across all 2,700 offline container rollouts, with every agent and judge evaluated at maximum native reasoning effort. Twenty-one of the 27 models clear Gate~1 on 92\% to 99\% of tasks, advancing 2,487 green builds (92.1\%) to the reference-guided judge panel (while Claude Opus 5.5 at 88 and Claude Sonnet 5.5 at 83 lose 8 and 13 tasks, respectively, to out-of-scope unit-test edits, which Claude Sonnet 5.6 and Opus 5.6 reduce to 0 and 4). Across those green builds, 1,323 rollouts achieve unanimous 3/3 \textbf{Resolved} status across 99 distinct tasks, whereas 1,164 fall into the Green-Test Trap. Panel verdicts reach unanimity on 65.7\% of green builds (1,323 approved at 3/3 and 312 rejected at 0/3). Among the 852 split verdicts, GPT-6 Astra serves as the primary quality filter, casting 561 of the 648 single-judge vetoes (86.6\%) and zero lone self-approvals. Requiring unanimous 3/3 approval blocks all 10 lone self-approvals cast by Claude Fable 5.2 (4) and Gemini 4 Carbon (6); consequently, leave-one-family-out (\textbf{LOFO}) unanimity leaves Claude Fable 5.2 (72), Claude Opus 5.5 (58), Gemini 4 Neon (54), Gemini 4 Hydrogen (49), Gemini 4 Carbon (46), and Claude Sonnet 5.5 (44) unchanged (and shifts Claude Sonnet 5.6 and Opus 5.6 by $+1$ each) while raising GPT-6 models once strict judge Astra is excluded. Across the 1,164 Green-Test Trap rollouts, judges most frequently cite regressions or incomplete edits, with at least one judge flagging \texttt{no\_regression} on 80.2\%, \texttt{behavior\_preserved} on 69.2\%, \texttt{fulfills\_review} on 59.6\%, and \texttt{substantive\_improvement} on 32.0\% of failed green builds.

Figures~\ref{fig:strata} and~\ref{fig:mcnemar_full} report stratified resolution rates and pairwise exact McNemar tests across all 351 model pairs. Across maintainability categories, resolution rates track the cross-file coordination demanded by the review: models score highest on localized Duplication ($n=20$, 58.9\% 27-model mean) and Complexity ($n=18$, 55.8\% mean) refactors, lower on Modularity ($n=33$, 46.2\% mean), and lowest on API Design ($n=25$, 40.3\% mean), where restructuring public interfaces requires updating every downstream caller without altering runtime behavior. On API Design, the top three open-weight models (Kimi-K3.1-Pro, Qwen3.8-2.4T-A95B, and Kimi-K3) trail the top three proprietary models by 33.3 percentage points (32.0\% vs.\ 65.3\%). A similar gap separates execution lanes: the leading proprietary trio resolves 85.7\% of scripted-language tasks and 80.0\% to 80.7\% of JVM, C/C++, and Rust tasks, whereas open-weight leaders fall to 24.3\% in Go and 19.1\% in multi-package TS/JS workspaces. Under 351-pair Holm-Bonferroni adjustment, 155 model pairs differ significantly ($p_{\mathrm{Holm}} < 0.05$). All nine frontier models (GPT-6.2 Astra, GPT-6.2 Sol, Claude Fable 5.2, GPT-6.1 Terra, GPT-6 Astra, GPT-6.1 Sol, Claude Sonnet 5.6, Claude Opus 5.6, and GPT-6.3 Astra, spanning 67\% to 79\%) show no significant internal pairwise differences after multiple-testing correction while significantly outperforming open-weight leader Kimi-K3.1-Pro (41\%, $p_{\mathrm{Holm}} \le 0.044$), GPT-6 Luna (40\%), and every remaining open-weight model; the top seven significantly beat Qwen4-Max (46\%, $p_{\mathrm{Holm}} \le 0.023$) and Claude Sonnet 5.5 (44\%, $p_{\mathrm{Holm}} \le 0.022$), six beat Gemini 4 Carbon (46\%, $p_{\mathrm{Holm}} \le 0.039$), the top three lead both Gemini 4 Hydrogen and Grok-4.7 (49\%, $p_{\mathrm{Holm}} \le 0.038$), and GPT-6.2 Astra significantly beats Gemini 4 Neon (54\%, $p_{\mathrm{Holm}} = 0.0011$).

\section{Interaction Horizons, Temporal Generalization, and Static Telemetry}
\label{app:extended_behaviour}
\label{app:temporal}
\label{app:objective_metrics}

\begin{figure*}[t]
\centering
\includegraphics[width=\textwidth]{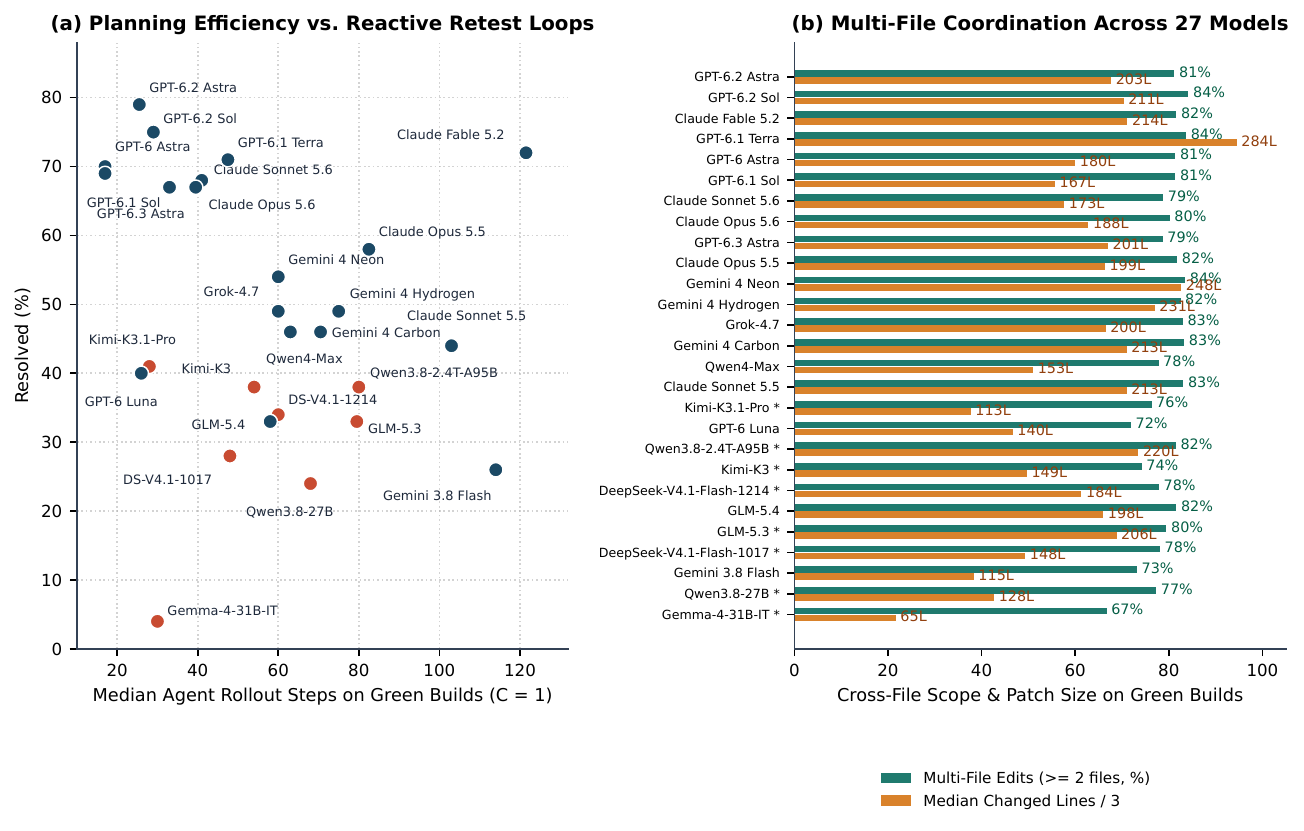}
\caption{Agent rollout behavior across all 27 models on the 2,487 Gate~1 green builds ($C=1$). (a) Median rollout steps versus unanimous 3/3 resolution, contrasting concise planning in GPT-6.1 Sol and GPT-6 Astra and thorough verification in Claude Fable 5.2 against unproductive churn in Gemini 3.8 Flash and GLM-5.3. (b) Share of green patches modifying two or more files alongside median changed lines.}
\label{fig:behaviour_full}
\end{figure*}

\begin{figure*}[t]
\centering
\includegraphics[width=\textwidth]{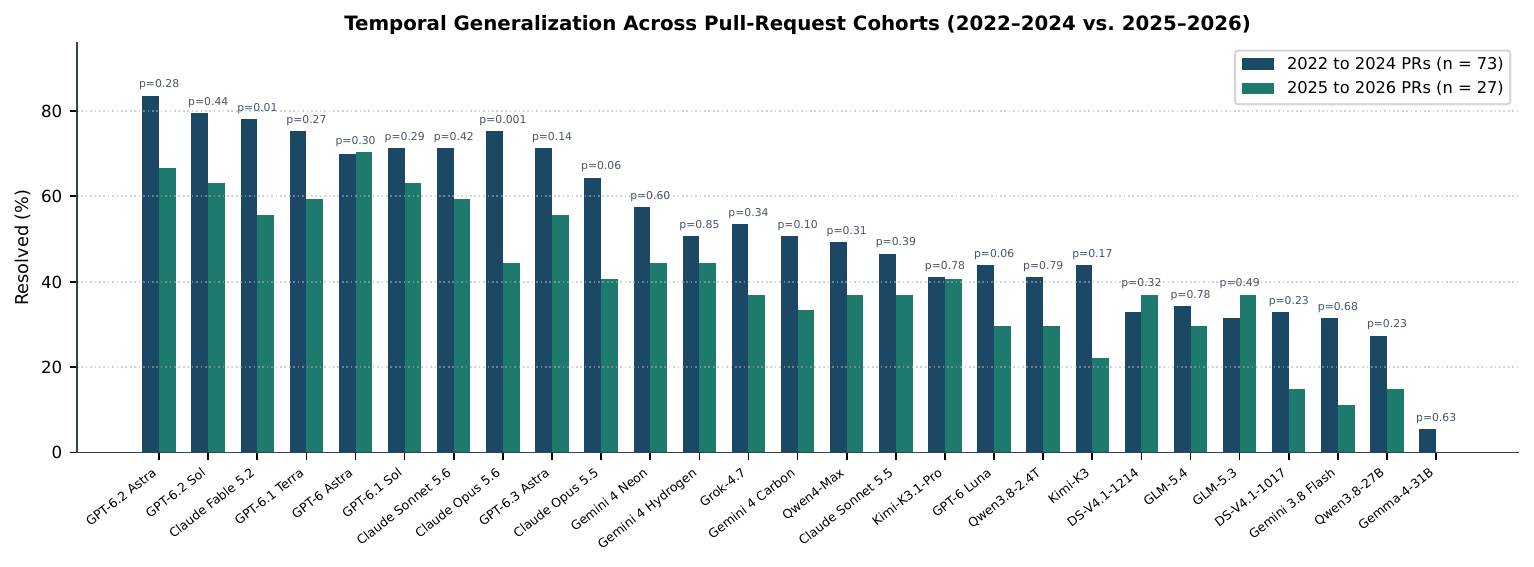}
\caption{Unanimous 3/3 resolution split between 2022 to 2024 pull requests ($n=73$) and 2025 to 2026 pull requests ($n=27$) across all 27 models, annotated with two-sided Spearman timestamp correlation $p$-values (26 of 27 non-significant with $\rho \in [-0.260, +0.101]$, $p_{\mathrm{Holm}} > 0.23$; only Claude Opus 5.6 reaches $\rho = -0.331$, $p_{\mathrm{Holm}} = 0.027$, non-significant on majority 2/3 at $p = 0.219$).}
\label{fig:contamination}
\end{figure*}

\begin{table*}[t]
\centering
\footnotesize
\setlength{\tabcolsep}{4.8pt}
\renewcommand{\arraystretch}{1.08}
\resizebox{\textwidth}{!}{%
\begin{tabular}{@{}llrrcccc@{}}
\toprule
\textbf{Benchmark} & \textbf{Primary Task} & \textbf{Tasks} & \textbf{Langs} & \textbf{Repo Docker} & \textbf{Real PR Review} & \textbf{Multi-Family Panel} & \textbf{Static Telemetry} \\
\midrule
HumanEval~\citep{chen2021codex} / BigCodeBench~\citep{zhuo2025bigcodebench} & Function synthesis & 164 / 1,140 & 1 & $\times$ & $\times$ & $\times$ & $\times$ \\
SWE-bench~\citep{jimenez2024swebench} & Fail-to-Pass bug repair & 2,294 & 1 & $\checkmark$ & $\times$ & $\times$ & $\times$ \\
SWE-CI~\citep{chen2026sweci} / MigrationBench~\citep{hong2026migration} & CI repair / migration & 100 / 300 & 1 & $\checkmark$ & $\times$ & $\times$ & $\times$ \\
CodeReviewer~\citep{li2022codereviewer} / CodeEditorBench~\citep{guo2024codeeditorbench} & Snippet review / edit & 1,000+ & 1 to 9 & $\times$ & $\checkmark$ & $\times$ & $\times$ \\
RefactorBench~\citep{gautam2025refactorbench} / SWE-Refactor~\citep{xu2026swerefactor} & Synthetic / Java refactor & 100+ & 1 & $\checkmark$ & $\times$ & $\times$ & $\checkmark$ \\
SWE-Atlas Refactoring~\citep{raghavendra2026sweatlas,scale2026sweatlasrelease} & Prompted refactoring & 70 & Multi & $\checkmark$ & $\times$ & $\times$ & $\times$ \\
\midrule
\textbf{\textsc{GoodCodeBench} (Ours)} & \textbf{Pass-to-Pass PR review} & \textbf{100} & \textbf{13} & \textbf{$\checkmark$} & \textbf{$\checkmark$} & \textbf{$\checkmark$} & \textbf{$\checkmark$} \\
\bottomrule
\end{tabular}%
}
\caption{Comparison of \textsc{GoodCodeBench} with code generation, bug-fixing, review, and refactoring suites.}
\label{tab:related_work}
\end{table*}

\begin{figure*}[t]
\centering
\includegraphics[width=\textwidth]{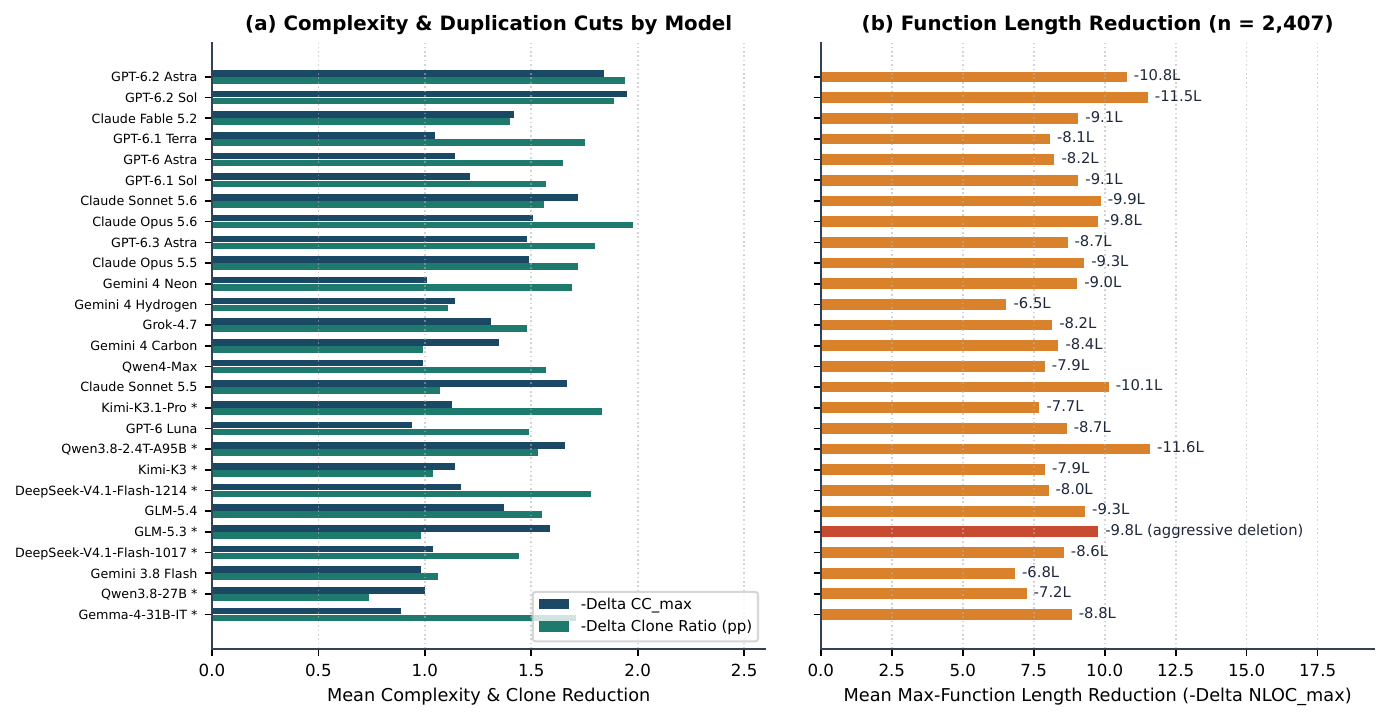}
\caption{Per-model deterministic static maintainability deltas ($\mathcal{O}$) across all 2,407 Gate~1 green builds with measurable target-file functions (27 models, 97 tasks): (a) peak cyclomatic complexity and Type-1 token-clone reductions; (b) maximum function-length reductions, illustrating how aggressive code deletion in GLM-5.3 ($\Delta\mathrm{NLOC}_{\max} = -9.77$) and Qwen3.8-2.4T-A95B ($-11.60$) inflates raw shrinkage despite 33\% and 38\% unanimous 3/3 resolution.}
\label{fig:objective_metrics}
\end{figure*}

\begin{table}[t]
\centering
\footnotesize
\setlength{\tabcolsep}{3.5pt}
\renewcommand{\arraystretch}{1.07}
\resizebox{\columnwidth}{!}{%
\begin{tabular}{@{}lrrrrr@{}}
\toprule
\textbf{Voting Stratum} & \textbf{$n$} & \textbf{$\Delta\mathrm{CC}_{\max}$} & \textbf{$\Delta\mathrm{CC}_{\mathrm{mean}}$} & \textbf{$\Delta\mathrm{NLOC}_{\max}$} & \textbf{$\Delta\mathrm{Clone}$ (pp)} \\
\midrule
Resolved (3/3 Pass) & 1,267 & $-1.63$ & $-0.306$ & $-9.88$ & $-2.16$ \\
Single-Judge Veto (Fail) & 631 & $-1.13$ & $-0.148$ & $-9.98$ & $-1.01$ \\
1/3 Lone Approval & 199 & $-0.57$ & $-0.218$ & $-2.66$ & $-0.23$ \\
0/3 Unanimous Reject & 310 & $-0.80$ & $-0.164$ & $-6.23$ & $-0.63$ \\
\midrule
Green-Test Trap ($< 3/3$) & 1,140 & $-0.95$ & $-0.165$ & $-7.68$ & $-0.76$ \\
\bottomrule
\end{tabular}%
}
\caption{Mean static maintainability deltas ($\mathcal{O}$) across three-judge voting strata on the 2,407 Gate~1 green builds with measurable target-file functions ($1{,}267 + 1{,}140 = 2{,}407$; 97 tasks, excluding 3 declaration-only files).}
\label{tab:obj_quadrants}
\end{table}

\begin{table}[t]
\centering
\footnotesize
\setlength{\tabcolsep}{3.5pt}
\renewcommand{\arraystretch}{1.06}
\resizebox{\columnwidth}{!}{%
\begin{tabular}{@{}lrrrrr@{}}
\toprule
\textbf{Model} & \textbf{$n$} & \textbf{$\Delta\mathrm{CC}_{\max}$} & \textbf{$\Delta\mathrm{CC}_{\mathrm{mean}}$} & \textbf{$\Delta\mathrm{NLOC}_{\max}$} & \textbf{$\Delta\mathrm{Clone}$ (pp)} \\
\midrule
GPT-6.2 Astra & 92 & $-1.84$ & $-0.352$ & $-10.78$ & $-1.94$ \\
GPT-6.2 Sol & 91 & $-1.95$ & $-0.263$ & $-11.52$ & $-1.89$ \\
Claude Fable 5.2 & 95 & $-1.42$ & $-0.185$ & $-9.07$ & $-1.40$ \\
GPT-6.1 Terra & 95 & $-1.05$ & $-0.166$ & $-8.07$ & $-1.75$ \\
GPT-6 Astra & 94 & $-1.14$ & $-0.184$ & $-8.23$ & $-1.65$ \\
GPT-6.1 Sol & 94 & $-1.21$ & $-0.218$ & $-9.07$ & $-1.57$ \\
Claude Sonnet 5.6 & 96 & $-1.72$ & $-0.236$ & $-9.86$ & $-1.56$ \\
Claude Opus 5.6 & 93 & $-1.51$ & $-0.228$ & $-9.75$ & $-1.98$ \\
GPT-6.3 Astra & 90 & $-1.48$ & $-0.317$ & $-8.69$ & $-1.80$ \\
Claude Opus 5.5 & 85 & $-1.49$ & $-0.176$ & $-9.28$ & $-1.72$ \\
Gemini 4 Neon & 94 & $-1.01$ & $-0.226$ & $-9.03$ & $-1.69$ \\
Gemini 4 Hydrogen & 93 & $-1.14$ & $-0.228$ & $-6.54$ & $-1.11$ \\
Grok-4.7 & 91 & $-1.31$ & $-0.306$ & $-8.15$ & $-1.48$ \\
Gemini 4 Carbon & 93 & $-1.35$ & $-0.187$ & $-8.37$ & $-0.99$ \\
Qwen4-Max & 96 & $-0.99$ & $-0.217$ & $-7.89$ & $-1.57$ \\
Claude Sonnet 5.5 & 81 & $-1.67$ & $-0.196$ & $-10.14$ & $-1.07$ \\
Kimi-K3.1-Pro$^*$ & 94 & $-1.13$ & $-0.222$ & $-7.70$ & $-1.83$ \\
GPT-6 Luna & 93 & $-0.94$ & $-0.226$ & $-8.66$ & $-1.49$ \\
Qwen3.8-2.4T-A95B$^*$ & 89 & $-1.66$ & $-0.369$ & $-11.60$ & $-1.53$ \\
Kimi-K3$^*$ & 90 & $-1.14$ & $-0.218$ & $-7.90$ & $-1.04$ \\
DeepSeek-V4.1-Flash-1214$^*$ & 92 & $-1.17$ & $-0.197$ & $-8.02$ & $-1.78$ \\
GLM-5.4 & 84 & $-1.37$ & $-0.329$ & $-9.31$ & $-1.55$ \\
GLM-5.3$^*$ & 75 & $-1.59$ & $-0.400$ & $-9.77$ & $-0.98$ \\
DeepSeek-V4.1-Flash-1017$^*$ & 93 & $-1.04$ & $-0.252$ & $-8.56$ & $-1.44$ \\
Gemini 3.8 Flash & 94 & $-0.98$ & $-0.226$ & $-6.84$ & $-1.06$ \\
Qwen3.8-27B$^*$ & 73 & $-1.00$ & $-0.198$ & $-7.25$ & $-0.74$ \\
Gemma-4-31B-IT$^*$ & 57 & $-0.89$ & $-0.122$ & $-8.84$ & $-1.71$ \\
\bottomrule
\end{tabular}%
}
\caption{Per-model mean static structural deltas ($\mathcal{O}$) across all 2,407 Gate~1 green builds with measurable target-file functions (97 tasks).}
\label{tab:obj_metrics}
\end{table}

Figures~\ref{fig:behaviour_full}, \ref{fig:contamination}, and~\ref{fig:objective_metrics} alongside Tables~\ref{tab:related_work}, \ref{tab:obj_quadrants}, and~\ref{tab:obj_metrics} summarize agent rollout dynamics, temporal cohort splits, benchmark scope, and static maintainability deltas. Across Gate~1 green builds, 26 of 27 models routinely edit two or more files (71.9\% to 84.2\% of patches), yet top solvers span distinct execution profiles: concise planners such as GPT-6.1 Sol, GPT-6 Astra, GPT-6.2 Astra, GPT-6.2 Sol, and GPT-6.3 Astra converge within 16 to 31 median steps on resolved patches, Claude Opus 5.6 and Sonnet 5.6 operate in 38 to 39.5 median steps, and Claude Fable 5.2 invests 121.5 median steps in thorough caller verification to record zero unanimous 0/3 rejections across all 98 green builds, contrasting with unproductive edit-test churn in Gemini 3.8 Flash (26\% resolution) and GLM-5.3 (33\% resolution). Across PR timestamps from 2022 to 2026, Spearman correlations with resolution stay non-significant for 26 of 27 models ($\rho \in [-0.260, +0.101]$, all $p_{\mathrm{Holm}} > 0.23$), with only Claude Opus 5.6 showing a significant drop on unanimous 3/3 ($\rho = -0.331$, $p_{\mathrm{Holm}} = 0.027$; non-significant on majority 2/3 at $p = 0.219$), ruling out a systematic post-cutoff contamination cliff; Table~\ref{tab:related_work} situates \textsc{GoodCodeBench} relative to synthesis~\citep{chen2021codex,zhuo2025bigcodebench}, issue and CI repair~\citep{jimenez2024swebench,chen2026sweci,hong2026migration}, snippet review~\citep{li2022codereviewer,guo2024codeeditorbench}, and refactoring suites~\citep{gautam2025refactorbench,xu2026swerefactor,raghavendra2026sweatlas,scale2026sweatlasrelease}. Across the $n=2{,}407$ green builds with measurable target-file functions (97 tasks; 80 runs on 3 declaration-only target files excluded), unanimous 3/3 passes ($n=1{,}267$) significantly outperform $<3/3$ Green-Test Traps ($n=1{,}140$) across all four static indicators (one-sided Mann-Whitney $p \le 0.0077$, two-sided $p \le 0.0155$), more than doubling mean complexity and token-clone reductions, whereas GLM-5.3's ($-9.77$, 33\%) and Qwen3.8-2.4T-A95B's ($-11.60$, 38\%) steep $\Delta\mathrm{NLOC}_{\max}$ cuts illustrate why raw static shrinkage must be paired with semantic review.

\end{document}